\documentclass[
 twocolumn,
 superscriptaddress,
 amsmath,amssymb,
 aps,prx
]{revtex4-2}

\usepackage{setspace}
\usepackage{verbatim}
\usepackage{siunitx}
\usepackage{booktabs}
\usepackage{tabularx}
\usepackage{multirow}
\usepackage{makecell}
\usepackage{graphicx}
\usepackage{dcolumn}
\usepackage{bm}
\usepackage{bbm}
\usepackage{bbold}
\usepackage{upgreek}
\usepackage{physics}
\usepackage{enumerate}
\usepackage[dvipsnames]{xcolor}
\definecolor{darkblue}{HTML}{023e8a}
\definecolor{darkred}{HTML}{780000}
\definecolor{darkgreen}{HTML}{005f73}
\definecolor{darkcyan}{HTML}{2a9d8f}
\usepackage[colorlinks=true,
            urlcolor=darkred,
            citecolor=darkblue,
            linkcolor=darkred,
            hypertexnames=false
            ]{hyperref}

\usepackage{color}

\newcommand{\affA}{State Key Laboratory of Artificial Microstructure and Mesoscopic Physics, School of Physics, Peking University, 100871 Beijing, China}
\newcommand{\affB}{Department of Physics I, Graduate School of Science, Kyoto University, Kyoto 606-8502, Japan}

\begin{document}

\title{Emergent Universality of First-Detection Statistics in Quantum-Chaotic Systems}

\author{Ranyang Yi}
\affiliation{\affA}
\author{Ruoyu Yin}
\email{yin.ruoyu.5v@kyoto-u.ac.jp}
\affiliation{\affA}
\affiliation{\affB}
\author{Hongzheng Zhao}
\email{hzhao@pku.edu.cn}
\affiliation{\affA}

\date{\today}
\begin{abstract}
Repeated measurements provide access to individual quantum trajectories while fundamentally reshaping the underlying dynamics through measurement backaction. Whether universal dynamical behavior can emerge in the resulting measurement records remains a central question in monitored quantum systems. Here we address this question by investigating the statistics of the first detection time of a prescribed target state in quantum-chaotic systems. Using random-matrix theory, we uncover a competition between spectral crowding and symmetry-dependent level repulsion that governs the emergence of long-lived quasi-dark modes. We show that, in the large-system limit, their spectral distribution gives rise to universal algebraic decay of the survival and first-detection probabilities, with exponents \(-\beta/2\) and \(-1-\beta/2\), respectively, where \(\beta\) is the Dyson index determined solely by the symmetry class of the underlying system. Extensive numerical simulations of random matrices and the generalized quarter-Sinai billiard confirm our predictions. Our results establish a direct connection between the spectral universality of quantum chaos and the emergence of dynamical universality in monitored quantum systems.
\end{abstract}
\maketitle
\let\oldaddcontentsline\addcontentsline
\renewcommand{\addcontentsline}[3]{}

\section{Introduction}
Measurement has traditionally been used to extract information about quantum systems. With the rapid development of quantum simulators and their measurement toolboxes, individual quantum trajectories have become experimentally accessible, allowing one to extract dynamical information that is otherwise lost upon ensemble averaging. Crucially, measurement can also fundamentally alter the evolution of quantum systems, providing a versatile control knob for engineering exotic steady states
\cite{Nakazato2003,Sayrin2011,Vijay2012,Barontini2015,Roy2020,Jian2020prb,Turkeshi2021,Lavasani2021,Lu2023prxq,Zhu2023prl,Gefen2023prb,Iqbal2024,pocklington2025accelerating,Zhao2025scipost,Evered2025Kitaev}
and nonequilibrium dynamics in monitored systems \cite{Patil2015,Li2018,Minev2019,Chan2019,Skinner2019,Soonwon2020,Huse2020prx,Jian2021prl,Keiji2022prl,Diehl2021prx,Noel2022,Fisher2023,Li2023prl,Google2023,koh2023measurement,Sam2024prxq,Vu2024,Thomas2025PRXQ,Yamamoto2026}.

A simple yet nontrivial setting within monitored systems is the first-detection problem: unitary evolution is periodically interrupted by measurements that probe whether a prescribed target state has been reached~\cite{Kempe2005,Krovi2006,Grunbaum2013,Dhar2015,Friedman2017,Lahiri2019}. The interplay between coherent evolution and measurement backaction gives rise to novel steady states, most notably the interference-induced dark states with desired properties that evade detection altogether
\cite{Zanardi1997,Krovi2006,Plenio2008,Caruso2009,Chin2013prl,Thiel2020dark,zanner2022coherent,Dittel2023,chen2026periodic}.

Beyond determining the long-time fate of the system, such an interplay also fundamentally affects its transient dynamics. Of particular interest are the statistical properties of the first-detection time, defined as the time at which the target state is first detected and the protocol terminates. Extensive studies have been devoted to this problem. For instance, in single-particle systems, characteristic long-time asymptotic dynamics of the first-detection probability and connections between quantum recurrence and topology have been established~\cite{Grunbaum2013,Sinkovicz2015,Sinkovicz2016,Dhar2015,Friedman2017,Longhi2024,Matteo2025,DiFresco2026,wang2026temporal}. More recently, these studies have been extended to selected many-body systems, revealing how quantum statistics and interactions can qualitatively modify detection processes~\cite{Dittel2023,Purkayastha2024,Walter2025}.

These studies have largely relied on specially structured unitary dynamics for which microscopic spectral information remains analytically accessible~\cite{Dhar2015,Friedman2017,Thiel2018PRL,Lahiri2019,Matteo2025,DelVecchio2026,DiFresco2026,Barkai2026prl,Stefanak2026recurrencein,wang2026temporal,Purkayastha2024,Walter2025}. However, 
quantum chaos occurs already for a single particle moving in a sufficiently complex geometry~\cite{McDonald1979,Schmit1984}
and is likewise ubiquitous in interacting many-body systems~\cite{DAlessio2016,Haake2018,Kos2018}, making the analytical tractability generally absent. A natural question thus arises: can chaotic systems exhibit universal first-detection behavior that is largely independent of microscopic details? 
Identifying universal dynamical behavior is a long-sought-after goal of nonequilibrium physics, both in closed and open quantum systems~\cite{Parker2019,Ho2022,Chan2022,Choi2023,Yoshimura2024,Luca2025,Hamazaki2025,yamamoto2026exact,Wang2026Nonunitarity,sieberer2025universality,Heyl2025,Perfetto2026}, as well as in classical complex systems~\cite{Bray2013,BenichouVoituriez2014,Masuda2017}. From a practical perspective, this can also provide crucial insights for designing efficient measurement-based quantum-search~\cite{Kempe2005,Shenvi2003,Childs2004,DelVecchio2026} 
and state-preparation algorithms~\cite{Nakazato2003,Roy2020,yin2025cat,Zhu2023prl}.

Here, we show that universal behavior indeed emerges in quantum-chaotic systems, both in the spectral statistics generated by repeated measurements and in the resulting long-time asymptotic first-detection dynamics. These features are determined solely by the symmetry class and are independent of the microscopic details of the underlying system.

We first characterize the spectral structure generated by the nonunitary evolution protocol, focusing on the radial density of long-lived eigenmodes. Exact dark modes, which evade detection indefinitely, generally require fine-tuning of the measurement protocol. By contrast, quasi-dark modes, whose detection probabilities are finite but tiny, arise generically and become increasingly abundant with system size due to spectral crowding; see Fig.~\ref{fig:protocol_overview}(b) dashed brown arrow. These modes can therefore substantially delay first detection. This tendency is counteracted, however, by level repulsion in quantum-chaotic spectra, whose strength depends strongly on symmetry; see Fig.~\ref{fig:protocol_overview}(b) solid green arrow. Their competition consequently produces distinct quasi-dark spectral distributions across different symmetry classes; see Fig.~\ref{fig:protocol_overview}(c).

This spectral universality directly translates into the dynamics. Both the first-detection and the survival probabilities [defined in Sec.~\ref{sec:Measurementprotocol}] exhibit universal algebraic long-time decay for large system sizes, with exponents determined solely by the symmetry class.

These results are obtained using random-matrix theory (RMT)~\cite{Haake2018,DAlessio2016}. We verify the predictions through extensive numerical simulations of both random-matrix ensembles and the quarter-Sinai billiard, a paradigmatic physical realization of single-particle quantum chaos~\cite{Schmit1984}. The latter demonstrates that our predictions extend beyond idealized RMT to concrete physical systems, making them directly relevant to experimental studies.

More broadly, our work bridges the study of quantum chaos in closed and open systems, revealing how spectral universality can give rise to dynamical universality under measurement.
\section{Settings}
\label{sec:protocol_spectrum}

\subsection{Measurement protocol}
\label{sec:Measurementprotocol}
\begin{figure*}[t]
    \centering
    \includegraphics[width=\textwidth]{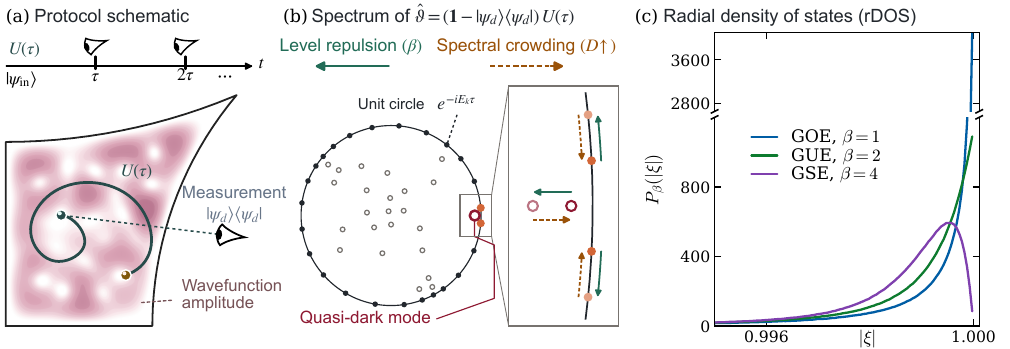}
    \caption{{(a) Schematic of the system. The black trajectory represents chaotic unitary evolution $U(\tau)$ from the initial state $|\psi_{\mathrm{in}}\rangle$ (gold dot). At intervals $\tau$, a projective measurement tests for the detection state $|\psi_d\rangle$ at the marked location (black dot). The background color denotes one eigenstate amplitude of the survival operator $\hat{\vartheta}=(\mathbf{1}-|\psi_d\rangle\langle\psi_d|)U(\tau)$ that governs the non-detection evolution of the quarter-Sinai billiard. (b) Eigenvalues $\xi$ of $\hat{\vartheta}$ can be determined through an electrostatic picture; see Eq.~\eqref{eq:charge_equation_main} in the main text. The bright modes (open circles) correspond to the equilibrium points of the electric fields generated by the static charges (black dots on the unit circle) 
    that lie at the eigenphases $e^{-iE_k\tau}$ of $U(\tau)$. A quasi-dark mode ($|\xi|{\to}1$) is highlighted as the dark red circle. The zoom region highlights the competition between the spectral crowding (dashed arrows), which brings two charges closer along the unit circle for larger dimension $D$ and pushes $\xi$ toward the unit circle, and the level repulsion (solid arrows), which makes small energy gaps less likely. (c) Stronger level repulsion at larger $\beta$ suppresses the radial density of quasi-dark modes for different random-matrix ensembles. As $|\xi|{\to}1$, the density rises sharply for the GOE, remains finite for the GUE, and tends to zero for the GSE, in agreement with the analytical prediction, Eq.~\eqref{eq:edge_behavior_main}. The broken vertical axis resolves the enhanced GOE density. We use $D=1000$ and ensemble average over $10^5$ realizations.}}  
    \label{fig:protocol_overview}
\end{figure*}

We consider a finite-dimensional system initially prepared in the normalized state
$|\psi_{\mathrm{in}}\rangle$.
It evolves under a fixed unitary operator $U(\tau)$, which may be generated by a static Hamiltonian $H$, $U(\tau)=e^{-i\tau H}$ (with $\hbar=1$),
or taken as the Floquet operator of a drive with period $\tau$. 
This unitary evolution
is periodically interrupted (with period $\tau$) by a projective measurement that tests whether the system is in the detection state $|\psi_d\rangle$. Fig.~\ref{fig:protocol_overview}(a) illustrates the protocol.

Each measurement yields either detection ($1$) or non-detection ($0$),
and the protocol stops at the first detection,
thus generating a binary sequence that terminates upon the first appearance of $1$.
The first detection time, quantified by the length of the measurement record sequence,
is a random variable
\cite{Grunbaum2013,Dhar2015,Friedman2017}.
We denote the probability that the first detection occurs at the $n$-th measurement by $F_n$.
Since each unsuccessful measurement removes the component along $|\psi_d\rangle$,
the measurement-induced process is described 
by the survival operator
\begin{equation}
    \hat{\vartheta}
    =
    \left(\mathbf{1}-|\psi_d\rangle\langle\psi_d|\right)U(\tau).
    \label{eq:survival_operator}
\end{equation}
Then the probability of the first detection at the $n$-th measurement is
$F_n = | \langle\psi_d| U(\tau)\hat{\vartheta}^{\,n-1} |\psi_{\mathrm{in}}\rangle |^2$,
where $\hat{\vartheta}^{\,n-1}$ describes the previous $n-1$ unsuccessful
measurements, while the final unitary step is followed by projection onto the detection state.
The probability of remaining undetected after $n$ measurements, i.e. the survival probability $S_n{=}1{-}\sum_{m=1}^{n}F_m$, takes a simpler form: 
\begin{equation}
    S_n = 
    \big\|
    \hat{\vartheta}^{n}
    |\psi_{\mathrm{in}}\rangle
    \big\|^2,
    \label{eq:survival_probability_main}
\end{equation}
where $S_0=1$.
By construction,
\begin{equation}
    F_n=S_{n-1}-S_n,
    \label{eq:first_detection_main}
\end{equation}
i.e. the realizations that drop out of the surviving ensemble at the $n$-th measurement are precisely those first detected there.
For analytical simplicity, we first analyze $S_n$ and then obtain $F_n$ directly from Eq.~\eqref{eq:first_detection_main}.

\subsection{Spectral decomposition: dark and bright modes}
To analyze $S_n$ and $F_n$ [Eqs. (\ref{eq:survival_probability_main},\ref{eq:first_detection_main})], 
we can employ the spectral decomposition of the nonunitary survival operator $\hat{\vartheta}$~\cite{Liu2022driving},    $\hat{\vartheta}|\xi_\mu^R\rangle=\xi_\mu|\xi_\mu^R\rangle,
    \,\,\,
    \langle\xi_\mu^L|\hat{\vartheta}=\xi_\mu\langle\xi_\mu^L|.$
We normalize the biorthogonal right and left eigenvectors separately to unity.
We then obtain
$\hat{\vartheta}^{\,n}|\psi_{\mathrm{in}}\rangle = 
\sum_\mu c_\mu\,\xi_\mu^{n}
|\xi_\mu^R \rangle$,
with  
$c_\mu=\langle\xi_\mu^L|\psi_{\mathrm{in}}\rangle/\langle\xi_\mu^L|\xi_\mu^R\rangle$.
Eq.~\eqref{eq:survival_probability_main} then becomes 
\begin{equation}
\begin{aligned}
    S_n &=
    S_\infty
    \, +
    \sum_{|\xi_\mu|,|\xi_\nu|<1}
    c_\mu^*c_\nu\,
    (\xi_\mu^* \xi_\nu)^n
    \langle\xi_\mu^R|\xi_\nu^R\rangle,
    \label{eq:Sn_spectral}
\end{aligned}
\end{equation}
with $S_\infty = \sum_{|\xi_\iota|=1} 
    |\langle \xi_\iota^L 
    |\psi_{\mathrm{in}}\rangle|^2.$
Here we note that all eigenvalues satisfy $|\xi_\mu|\le1$, which separates two classes of modes.
For modes $|\xi_\mu|<1$, which we term bright modes, measurements will deplete their weight as time evolves with the decaying rate controlled by $1-|\xi_\mu|$. 
Exceptional cases can arise when $|\xi_\mu|=1$, and the corresponding modes, which we term dark modes, can never be detected. This thus results in the asymptotic survival $S_\infty$ in Eq.~\eqref{eq:Sn_spectral}, the overlap of the initial state with the dark subspace. These dark modes can be constructed in the degenerate eigenspace of the unitary evolution $U(\tau)$ by creating linear combinations orthogonal to $|\psi_d\rangle$ \cite{Thiel2020dark}. Accordingly, modes with $0 < 1-|\xi_\mu|\ll1$ decay slowly and are called {\em quasi-dark} modes.

At early times (small $n$ in Eq.~\eqref{eq:Sn_spectral}), many bright modes contribute to the dynamics of the survival probability, and their interference can make the dynamics sensitive to the microscopic details of the model. 
At long times,
however, faster-decaying bright modes are suppressed and hence quasi-dark modes come to dominate.
Their collective contribution produces universal behaviors determined by the symmetry class. 
To understand these behaviors, 
we now introduce an electrostatic picture connecting the survival spectrum to the underlying unitary
evolution.

\subsection{Electrostatic picture of quasi-dark modes}
A trivial eigenvalue of the bright modes reads $\xi=0$, with the eigenvector $U^{-1}(\tau)|\psi_d\rangle$ that is detected with certainty at the first measurement. Apart from it, other
eigenvalues can be determined by identifying the roots of the secular equation~\cite{Grunbaum2013,Yin2019,Liu2022driving},
\begin{equation}
    \sum_{k=1}^{D}\frac{p_k}{\xi-e^{-iE_k\tau}}=0,
    \label{eq:charge_equation_main}
\end{equation}
where $D$ is the number of distinct eigenphases $e^{-iE_k\tau}$ of $U(\tau)$, $p_k=\langle\psi_d|\hat{\Pi}_k|\psi_d \rangle$ denotes the overlap of the detection state with the corresponding eigenspace, 
whose projector is
$\hat{\Pi}_k=\sum_{i=1}^{g_k}|E_{k,i}\rangle\langle E_{k,i}|$ with $g_k$ the degeneracy of $e^{-iE_k\tau}$.  $p_k>0$ and $\sum_k p_k=1$.

The consequence of
Eq.~\eqref{eq:charge_equation_main} can be understood intuitively through an electrostatic picture (Fig.~\ref{fig:protocol_overview}(b)).
The eigenvalue $e^{-iE_k\tau}$
marks the position of 
a charge of strength $p_k$ (black dots on the unit circle in Fig.~\ref{fig:protocol_overview}(b)).
Importantly, at each root the total field vanishes, so the bright modes with $\xi_\mu$ correspond to the equilibrium points of the electric fields generated by these static charges.
These points lie inside the convex hull of the charges, hence strictly inside the unit disk, and their moduli set the decay factors in Eq.~\eqref{eq:Sn_spectral}.

This electrostatic picture makes the appearance of quasi-dark modes intuitive.
Two nearly coincident charges on the circle dominate the field in their vicinity, selecting a nearby equilibrium point just inside
the unit circle, yielding a quasi-dark mode
(red circle in Fig.~\ref{fig:protocol_overview}(b)).
This local dominance also makes the quasi-dark mode quantitatively accessible,
though locating all roots of Eq.~\eqref{eq:charge_equation_main} for a large system is generally intractable. 
For such a pair~(boxed pair in Fig.~\ref{fig:protocol_overview}(b)), with levels $E_a\approx E_b$ and phase separation $2\delta:=\tau|E_a-E_b| \ll 1$, 
expanding Eq.~\eqref{eq:charge_equation_main} in the small parameter $\delta$ yields~\cite{Yin2019}
\begin{equation}
    1-|\xi|
    =
    \frac{p_ap_b}{2(p_a+p_b)^3}
    \left[ (E_a-E_b) \tau \right]^2
    +
    \mathcal{O}((\tau |E_a-E_b|)^3).
    \label{eq:second_order_main}
\end{equation}
See details of the derivation in Sec.~\ref{app:perturbation} of the Supplementary Materials (SM).
The pair thus holds the quasi-dark $\xi$ just inside the unit circle, at a depth quadratic in the phase separation. 

In analytically tractable models, $E_k$, $p_k$ and hence $\xi$ can be computed explicitly. By contrast,
for a generic quantum-chaotic system with a dense spectrum, they are generally hard to obtain. Yet, one can still estimate the statistical behavior of the appearance of quasi-dark modes:
with $D$ distinct levels and typical overlaps $p_k\sim1/D$, Eq.~\eqref{eq:second_order_main} gives
$1-|\xi|\sim D\tau^2(\Delta E)^2$,
with $\Delta E$ being the level spacing between the neighboring two energies.
For a given fixed bandwidth of the entire spectrum, 
the mean level spacing scales as 
$\langle\Delta E\rangle\sim1/D$, 
so spectral crowding pushes the $\xi$ toward the unit circle, as indicated by the brown dashed arrows in the zoom region of
Fig.~\ref{fig:protocol_overview}(b).
However, this tendency is statistically counteracted by level repulsion in quantum-chaotic systems (green arrows in
Fig.~\ref{fig:protocol_overview}(b)). Therefore, stronger level repulsion makes small energy gaps less likely, thereby suppressing the occurrence of quasi-dark modes generated by closely spaced levels. Importantly, the strength of this suppression depends on the symmetry class and can be captured within RMT.

\subsection{Level statistics in random-matrix ensembles}
\label{sec:ensembles}
RMT provides a statistical description of the spectral properties of quantum-chaotic systems, irrespective of their microscopic details~\cite{Haake2018,DAlessio2016}. Its basic idea is to model a physical system with a random matrix subject to the same symmetry constraints.
In the main text, we focus on the unitary evolution in Eq.~\eqref{eq:survival_operator} generated through a static Hamiltonian, $U(\tau)=\exp(-i\tau H)$.
Generalization to Floquet operator is discussed in Sec.~\ref{app:circular_ensembles}.

We generate random matrices by drawing their independent matrix elements from Gaussian distributions. The three ensembles considered here differ in their symmetries.
The Gaussian orthogonal ensemble (GOE) applies when time-reversal symmetry \(\mathcal{T}\) is present and \(\mathcal{T}^2=+1\), as in spinless time-reversal-invariant systems. The Gaussian unitary ensemble (GUE) applies when the relevant antiunitary symmetry is absent. The Gaussian symplectic ensemble (GSE) applies to time-reversal-invariant systems with \(\mathcal{T}^2=-1\), such as half-integer-spin systems without spin-rotation symmetry.

Level repulsion can be quantified via
$s=\Delta E/\langle\Delta E\rangle$, which measures the separation of
neighboring levels in units of the mean spacing. Its probability distribution is well approximated by the Wigner surmise~\cite{Guhr1998},
\begin{equation}
    W_\beta(s)=A_\beta \,s^\beta e^{-B_\beta s^2},
    \label{eq:wigner_dyson_main}
\end{equation}
where \(\beta\) is the Dyson index, taking the values \(1\), \(2\), and \(4\) for the GOE, GUE, and GSE, respectively~\cite{Haake2018,DAlessio2016}.
The constants $A_\beta$ and $B_\beta$ fix the normalization and mean
spacing; their values are given in Sec.~\ref{app:distribution}.
Crucially, the small-spacing behavior \(W_\beta(s)\sim s^\beta\) implies that larger \(\beta\) leads to stronger level repulsion, thereby suppressing the occurrence of closely spaced energy levels responsible for the formation of quasi-dark modes [Eq.~\eqref{eq:second_order_main}].

For the GOE and GUE, generic measurement periods leave no exact
dark states. In the GSE, by contrast, $\mathcal{T}^2=-1$ leads to
Kramers degeneracy, so each energy level is twofold degenerate.
Since detection projects onto a single state, each Kramers pair
contains a linear combination orthogonal to the detection state.
This combination remains undetectable under time evolution and
is therefore an intrinsic dark state. These symmetry-enforced dark states do not participate in
measurement-induced decay. To study this decay, we retain only
the detector-coupled direction in each Kramers pair.
Each pair is then treated as one effective level, with its
detector weight given by the sum over the two partners.
The GSE calculations below use this effective $D$-dimensional space.
Accordingly, the initial state is chosen as a superposition of the retained
detector-coupled states.

\section{Spectral distribution}
\label{sec:survival_spectrum}
Symmetry controls the radial density of quasi-dark modes
near the unit circle. We now employ RMT to show that this density diverges in the GOE, remains finite in the GUE, and vanishes
linearly in the GSE. 

The radial density of states (rDOS) of the survival operator can be defined as,
\begin{equation}
    P_\beta(|\xi|)
    =
    \overline{
        \frac{1}{D}
        \sum_{0<|\xi_\mu|<1}
        \delta\!\left(|\xi|-|\xi_\mu|\right)
    },
    \qquad 0\leq|\xi|<1,
    \label{eq:radial_distribution_main}
\end{equation}
where the overbar denotes averaging over the random-matrix ensemble with the  Dyson index \(\beta\). Note that exact dark states with \(|\xi|=1\) are excluded. Throughout this work, we distinguish the rDOS of the survival operator from the energy-level density of the underlying Hamiltonian.

The perturbative expression in Eq.~\eqref{eq:second_order_main}
relates the radial displacement to the neighboring energy gap
$\Delta E=|E_a-E_b|$ 
and the detector overlaps $p_a$ and $p_b$.
We use the Wigner surmise in Eq.~\eqref{eq:wigner_dyson_main}
to describe the statistics of $\Delta E$.
The detector overlaps follow the generalized Porter-Thomas
distribution in the large-$D$ limit~\cite{Guhr1998}.
Using these statistics in Eq.~\eqref{eq:radial_distribution_main},
we obtain 
\begin{equation}
\begin{aligned}
    P_\beta(|\xi|)=&
    \frac{\mathcal C_\beta}{\tau^\beta}\,D^{\beta/2}(1-|\xi|)^{\beta/2-1}\\
    &\times\left[\beta+\frac{4DB_\beta}{\tau^2}(1-|\xi|)\right]^{-3\beta/2},
\end{aligned}
\label{eq:general_distribution_main}
\end{equation}
with the prefactor depending on the symmetry class
\begin{equation}
    \mathcal C_\beta=
    \frac{\beta^\beta\sqrt{\pi}A_\beta\Gamma(3\beta/2)}
    {\sqrt{B_\beta}[\Gamma(\beta/2)]^2}.
    \label{eq:radial_prefactor_main}
\end{equation}
Detailed derivation is given in Sec.~\ref{app:distribution}.
Most importantly, as $|\xi|\to1$,
Eq.~\eqref{eq:general_distribution_main} yields the asymptotic form
\begin{equation}
    P_\beta(|\xi|)
    \sim
    (1-|\xi|)^{\beta/2-1}.
    \label{eq:edge_behavior_main}
\end{equation}
Consequently, while smaller spacings seemingly result in a
large rDOS close to the unit circle, different symmetry classes
indeed strongly affect its behavior due to level repulsion.
Concretely, as $|\xi|\to1$, the rDOS diverges for the GOE ($\beta=1$), approaches a nonzero constant for the GUE ($\beta=2$), and vanishes linearly for the GSE ($\beta=4$).

To verify our predictions numerically, we generate independent
Gaussian random matrices, construct their survival operators,
and directly diagonalize each operator~\footnote{In the random-matrix simulations, we use the normalized initial
and detection states
$|\psi_{\mathrm{in}}\rangle=(1,0,\ldots,0)^{\mathsf T}$ and
$|\psi_d\rangle=(0,1,0,\ldots,0)^{\mathsf T}$.
By ensemble invariance, this fixed choice is equivalent to randomizing
their common orientation relative to the Hamiltonian. The universal
scaling laws therefore do not depend on these particular basis vectors.
In the GSE dynamics, these vectors refer to the effective
detector-coupled space defined in Sec.~\ref{sec:ensembles}. Also, in all Gaussian random-matrix spectral and
dynamical simulations, we choose
$\tau=2\pi/(E_{\max}-E_{\min})$ separately for each realization.
The two extreme energy levels then correspond to the same
eigenvalue of $U(\tau)$, producing one exact dark state
\cite{Thiel2020dark}. However, our prediction does not rely on the existence or the specific form of the dark states.
}. 
We then collect the
nonzero bright eigenvalues and average their rDOS over realizations.
To examine the spectral behavior near the unit circle, we focus
on the range $0.995\leq|\xi|<1$ and plot the result in Fig.~\ref{fig:protocol_overview}(c). 
The omitted eigenvalues further
inside the disk constitute only a small fraction of the bright
spectrum. 
The rDOS of GUE (green) remains finite, and the rDOS of GSE (purple) decreases toward zero.
By contrast, the blue GOE curve rises sharply toward the unit circle, where we use the broken vertical axis to
resolve this strong enhancement.

While all these observations are consistent with our analytical prediction in
Eq.~\eqref{eq:edge_behavior_main}, higher-order contributions that cannot be captured by Eq.~\eqref{eq:second_order_main}, in principle, can still change the asymptotic behavior of the rDOS as $|\xi|\to1$, especially for systems of large size $D$.
To study this, we note that
Eq.~\eqref{eq:general_distribution_main} has the scaling form
$P_\beta(|\xi|)= D\mathcal{F}_\beta(u)$ 
with $u=D(1-|\xi|)$, where the scaling function $\mathcal{F}_\beta$ is independent of $D$.
To test whether the scaling persists in the thermodynamic limit,
we extend the numerical diagonalization to larger system sizes.
Thus, plotting $P_\beta(|\xi|)/D$ against $u=D(1-|\xi|)$
removes the explicit dependence on $D$ and should collapse
the distributions for different system sizes.
For $u\to0$, we obtain
\begin{equation}
    {P_\beta(|\xi|)/D}
    \propto u^{\beta/2-1},
    \label{eq:edge_density_scaling}
\end{equation}
with the scaling exponents ${-1/2}$, $0$, and $1$ for the GOE, GUE,
and GSE, respectively.

\begin{figure}[t]
    \centering
    \includegraphics[width=\linewidth]{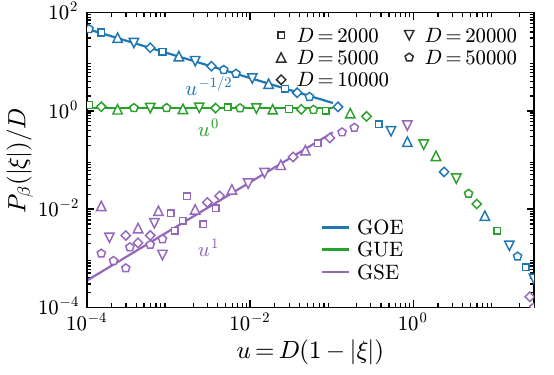}
    \caption{{Finite-size scaling of the bright spectrum. The rescaled rDOS $P_\beta(|\xi|)/D$ is plotted against $u=D(1-|\xi|)$ on logarithmic axes. Blue, green, and purple denote the GOE ($\beta=1$), GUE ($\beta=2$), and GSE ($\beta=4$), respectively. Marker shapes indicate the system sizes $D$ listed in the legend. The solid lines are guides to the eye with slopes $-1/2$, $0$, and $1$, respectively, in the range $10^{-4}\leq u\leq10^{-1}$. Each ensemble and size uses $1000$ realizations. The collapse of the rescaled curves and their agreement with the small-$u$ power laws at larger $D$ support the asymptotic scaling predicted by Eq.~\eqref{eq:edge_density_scaling} in the thermodynamic limit.}}
    \label{fig:edge_finite_size}
\end{figure}

In Fig.~\ref{fig:edge_finite_size}, we vary $|\xi|$ and the system size for different ensembles and find that the rescaled rDOS exhibits a near-perfect data collapse over the entire numerically accessible range, $10^{-4}\leq u\leq 30$. In particular, the numerical results show remarkable agreement with the predicted scaling behavior in the small-$u$ regime. The blue, green, and purple solid lines indicate the power laws $u^{-1/2}$, $u^0$, and $u^1$, respectively, as guides to the eye.

In the small-$u$ regime, the GSE data exhibit fluctuations around the purple solid line, particularly for $D=5000$ (purple upward triangles). These fluctuations arise from finite-size effects, as fewer bright eigenvalues can exist when $|\xi|$ approaches unity. Importantly, the fluctuations are substantially suppressed at larger system sizes, as illustrated by the data for $D=50000$ (purple pentagons). This convergence provides strong numerical evidence that Eq.~\eqref{eq:general_distribution_main} correctly captures the asymptotic scaling behavior in the thermodynamic limit.

\section{Dynamics}
\label{sec:dynamics}

We connect the spectral results above to first-detection dynamics and show that distinct dynamical regimes emerge depending on whether the underlying spectral correlations can be resolved.

Physically, resolving the mean level spacing \(\Delta=(E_{\max}-E_{\min})/D\) requires the Heisenberg time \(t_H=2\pi/\Delta\). 
With our choice of measurement period \(\tau=2\pi/(E_{\max}-E_{\min})\), this corresponds to \(t_H=D\tau\), or \(D\) measurements. 
For \(n\ll D\), repeated measurements deplete only a small fraction of the total probability.
After an initial transient, chaotic evolution repopulates the detection state with approximately the same probability weight on average at each step. Consequently, the ensemble-averaged first-detection probability remains nearly constant. This can be shown analytically using the quantum renewal equation~\cite{Friedman2017}; see Sec.~\ref{app:early_dynamics} for details. 
Crucially, spectral correlations of the level spacing remain unresolved in this regime, while they become important at longer times (\(n\gg D\)).

\begin{figure*}[t]
    \centering
    \includegraphics[width=\textwidth]{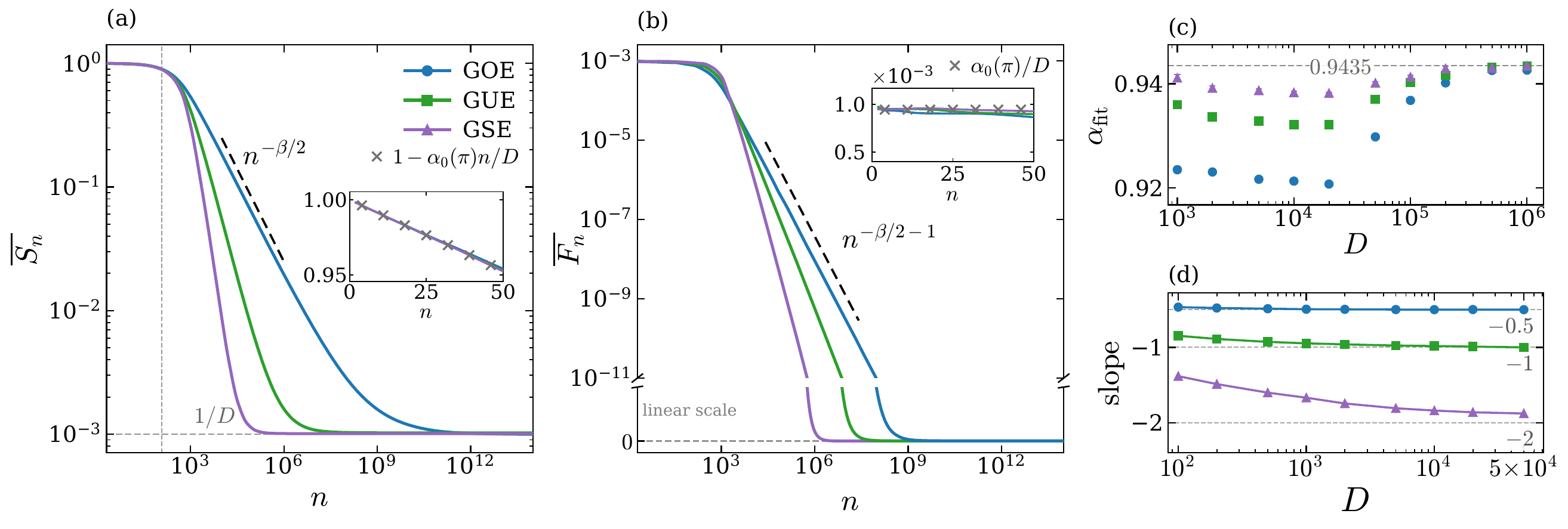}
    \caption{
    Survival and first-detection dynamics in the three Gaussian
    random-matrix ensembles. Blue circles, green squares, and purple
    triangles denote the GOE, GUE, and GSE, respectively. The ensemble averages use $10^{5}$ independent
    random-matrix realizations.
    (a) Ensemble-averaged survival probability for $D=1000$.
    The early common decay crosses over to the symmetry-dependent
    power-law decay $\overline{S_n}-\overline{S_\infty}\propto n^{-\beta/2}$. 
    This crossover occurs around the vertical gray dashed line.
    (b) First-detection probability for $D=1000$.
    In the power-law regime,
    $\overline{F_n}\propto n^{-1-\beta/2}$.
    The upper part uses a logarithmic scale for
    $\overline{F_n}\geq10^{-11}$, whereas the lower part uses a
    linear scale for $0\leq\overline{F_n}\leq10^{-11}$ to display
    the final approach to zero. The insets in (a) and (b) show the early-time behavior on linear axes for $0\leq n\leq50$. Gray crosses show the corresponding predictions based on Eq.~\eqref{eq:early_linear_main}, $1-\alpha_0(\pi)n/D$ in (a) and $\alpha_0(\pi)/D$ in (b). The numerical curves agree with these predictions.
    (c) Fitted early-time decay coefficient versus $D$.
    The fits use the sampled points satisfying
    $0.97\leq\overline{S_n}\leq1$.
    The horizontal dashed line marks the large-$D$ renewal-theory
    value $\alpha_0(\pi) \approx 0.9435$.
    (d) Fitted long-time survival exponents versus $D$. The fits use the sampled points satisfying $0.01\leq\overline{S_n}\leq0.1$. The horizontal dashed lines mark the theoretical values $-1/2$, $-1$, and $-2$ for the GOE, GUE, and GSE, respectively.
    }
    \label{fig:result}
\end{figure*}

Concretely, 
the quantum renewal equation gives the
leading large-$D$ result at early times
\begin{equation}
    \overline{S_n} = 1-\alpha_0(\tau) n/D
    + \mathcal{O}(n/D^2),
    \qquad 1\ll n\ll D.
    \label{eq:early_linear_main}
\end{equation}
For the Gaussian random-matrix ensembles considered here,
$\alpha_0(\tau)$ at fixed $\tau$ depends only on the global energy-level density of the random matrix in the large-$D$ limit. Since this density is the same
for all three ensembles, $\alpha_0(\tau)$ is independent of the
symmetry class. Numerical evaluation gives
$\alpha_0(\pi)\approx0.9435$ in this limit
(see Sec.~\ref{app:early_dynamics}).
Consequently, the survival probability decays linearly in time,
while the first-detection probability remains approximately constant,
$\overline{F_n}=\alpha_0(\tau)/D+\mathcal{O}(1/D^2)$.

We numerically verify this using Gaussian random matrices and obtain the ensemble-averaged values $\overline{S_n}$ and $\overline{F_n}$. As shown in Fig.~\ref{fig:result}, we depict these two quantities in panels (a) and (b) for $D=1000$, respectively. In the inset of Fig.~\ref{fig:result}(a), the survival curves for the three ensembles nearly coincide and decrease approximately linearly over $0\leq n\leq50$, in agreement with Eq.~\eqref{eq:early_linear_main} (gray crosses). Over the same interval, the first-detection probability remains nearly constant, as shown in the inset of Fig.~\ref{fig:result}(b).

We further extract the early-time decay coefficient
of the survival probability using the data within the range $0.97\leq\overline{S_n}\leq1$ by numerically fitting
$\overline{S_n}=1-\alpha_{\mathrm{fit}}n/D$. As shown in  Fig.~\ref{fig:result}(c), at large $D$, the fitted coefficients for all three ensembles agree
well with our analytical prediction $\alpha_0(\pi)\approx0.9435$, thus
supporting the leading large-$D$ result in
Eq.~\eqref{eq:early_linear_main}. The gray crosses in the inset of Fig.~\ref{fig:result}(b)
show the corresponding prediction $\overline{F_n}=\alpha_0(\pi)/D$,
which also agrees with the numerical data.

As time evolves, different bright modes acquire
different phases. The off-diagonal interference terms in
Eq.~\eqref{eq:Sn_spectral} largely cancel under ensemble
averaging, leaving the diagonal contributions to dominate. At long times, the factor $|\xi|^{2n}$ suppresses
modes that are deep inside the unit disk, leaving quasi-dark modes
to dominate survival probability. 
As detailed in Sec.~\ref{app:intermediate_dynamics}, ensemble averaging over realizations allows us to express the
leading survival contribution through the rDOS [Eq.~\eqref{eq:general_distribution_main}],
\begin{equation}
    \overline{S_n}-\overline{S_\infty}
    \sim
    \int_0^1|\xi|^{2n}P_\beta(|\xi|)\,d|\xi|,
    \qquad  n \gg D.
    \label{eq:survival_integral_main}
\end{equation}
Substituting the asymptotic form of $P_\beta(|\xi|)$ as
$|\xi|\to1$ [Eq.~\eqref{eq:edge_behavior_main}] into
Eq.~\eqref{eq:survival_integral_main} and using
$F_n=S_{n-1}-S_n$, we obtain 
\begin{equation}
    \overline{S_n}-\overline{S_\infty}\propto(n/D)^{-\beta/2},
    \qquad
    \overline{F_n}\propto\frac{1}{D}(n/D)^{-1-\beta/2}.
    \label{eq:power_law_main}
\end{equation}
Consequently, symmetry plays a fundamental role in determining the scaling exponent of the power-law decay in both the survival and first detection probabilities. 

We verify these results at fixed $D=1000$ in Fig.~\ref{fig:result}(a) and (b). Shortly after the initial transient and over a wide range of time window, the survival and first-detection probability for different symmetry classes clearly
separate as the quasi-dark modes take over. Both results exhibit a power-law decay in time, manifested as a straight line in a double log scale (black dashed lines as guides to the eye). 
Such decay is slowest in the
GOE, intermediate in the GUE, and fastest in the GSE. For each ensemble and system size $D$, we obtain the decay exponent
shown in Fig.~\ref{fig:result}(d) by fitting $\log\overline{S_n}$
against $\log n$ over $0.01\leq\overline{S_n}\leq0.1$.
As $D$ increases, the fitted exponents approach the predicted
values, confirming the validity of our 
analytical prediction Eq.~\eqref{eq:power_law_main}.

We also notice that an individual realization eventually develops
an exponential tail set by its slowest populated bright mode
\cite{Friedman2017,Liu2022driving,Thiel2020dark}.
However, this decay rate varies across realizations and hence no distinct
exponential tail is observed in the ensemble-averaged dynamics. As $n\to\infty$, due to the existence of one dark mode \cite{Note1}, $\overline{S_n}$ saturates at a plateau value while $\overline{F_n}$ drops to zero accordingly; see horizontal gray dashed lines in Fig.~\ref{fig:result}(a) and (b).

\section{Physical models beyond RMT}
\label{sec:physical_models}

{These universal features extend beyond random-matrix ensembles and also emerge in concrete physical systems, e.g., chaotic billiard systems. {By tuning the magnetic field and the spin-orbit coupling, the level spacing statistics can be tuned between distinct symmetry classes~\cite{Schmit1984,StockmannStein1990,Barnett2006,YeWang2026}.} 
This physical setting is also experimentally implementable, for instance, in cold atomic and cavity QED systems
\cite{Verstraten2025,Kudrolli1995,Barth1999,Andersen2006}.}

\begin{figure}[t]
    \centering
    \includegraphics[width=\linewidth]{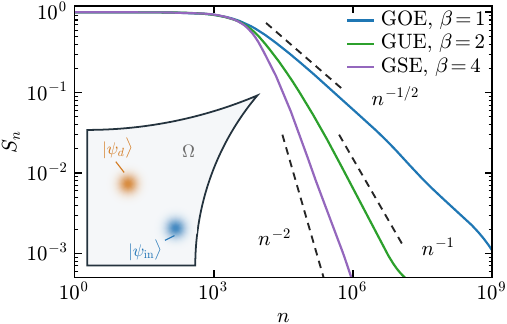}
    \caption{Survival probability $S_n$ in the chaotic billiard. Solid curves show the numerical results for the GOE (blue), GUE (green), and GSE (purple). Black dashed lines indicate the predicted long-time scalings $n^{-1/2}$, $n^{-1}$, and $n^{-2}$, respectively. The agreement shows that the symmetry-dependent survival decay predicted for random matrices also occurs in this physical billiard system. The inset shows the geometry of the generalized quarter-Sinai billiard, with the domain $\Omega$ bounded by two straight walls and two concave circular arcs. The localized Gaussian packets represent the initial state $|\psi_{\rm in}\rangle$ (blue) and the detection state $|\psi_d\rangle$ (orange). See Sec.~\ref{app:billiard_numerics} for the simulation parameters and numerical details.}
    \label{fig:billiard_survival}
\end{figure}

We consider a particle of mass $m$ and charge $q$ confined to the generalized quarter-Sinai domain $\Omega$ shown in the inset of Fig.~\ref{fig:billiard_survival}. 
Two concave circular arcs meet at the upper right corner, with the straight walls meeting at the lower left corner; details of the geometry are shown in Sec.~\ref{app:billiard_numerics}. 

We first consider the orbital Hamiltonian in a uniform perpendicular magnetic field $B$,
\begin{equation}
    H=\frac{\bm{\Pi}^{\,2}}{2m},\  \bm{\Pi}=-i\bm{\nabla}-q\mathbf A(\mathbf r),
    \label{eq:billiard_continuum}
\end{equation}
where $\bm{\Pi}$ is the kinetic momentum and $\mathbf A$ is the magnetic vector potential.
In the absence of the magnetic field, we choose $\mathbf A=0$. This Hamiltonian preserves time-reversal symmetry and the eigenspectrum follows GOE statistics. A nonzero magnetic field breaks this symmetry, resulting in the GUE statistics~\cite{RobnikBerry1985}.

To realize the GSE statistics, we return to $B=0$ and include the spin-$1/2$ degree of freedom by adding the Rashba spin--orbit coupling,
\begin{equation}
    V=\frac{\alpha_{\mathrm{SO}}}{m}
      (\sigma_x p_y-\sigma_y p_x).
    \label{eq:billiard_spin_orbit}
\end{equation}
Here $\mathbf p=-i\bm{\nabla}$, $\sigma_x$ and $\sigma_y$
are Pauli matrices, and $\alpha_{\mathrm{SO}}$ is the Rashba
coupling strength. The Hamiltonian now breaks spin-rotation symmetry while preserving spin-$1/2$ time reversal with $\mathcal T^2=-1$. It therefore realizes the GSE with Kramers-paired energy levels \cite{Csordas2006}.
In Sec.~\ref{app:billiard_numerics}, we have numerically verified that the unfolded level-spacing statistics agree with Eq.~\eqref{eq:wigner_dyson_main} in different symmetry classes. 

The initial and detection states are chosen as the localized Gaussian packets shown in the inset of Fig.~\ref{fig:billiard_survival}. To reduce the computational cost, we project the system onto a selected energy window which dominates the time evolution; see details in Sec.~\ref{app:billiard_numerics}. We further calculate the survival probability and compare it with RMT predictions.

At early times, the three survival curves in Fig.~\ref{fig:billiard_survival} nearly coincide.
This behavior is consistent with the RMT in Sec.~IV, and similar energy-level densities of the three billiard Hamiltonians lead to similar
early-time survival dynamics.
At long times, the curves separate and follow the power law scaling (black dashed lines in Fig.~\ref{fig:billiard_survival}), $S_n-S_\infty\propto n^{-\beta/2}$, with exponents $-1/2$, $-1$, and $-2$ for the GOE, GUE, and GSE, respectively
~\footnote{We attribute the small deviations from the predicted slopes to finite-size effects that arise when we discretize the continuum billiard on a lattice with finite spacing. At very late times, projecting the system onto the selected energy window causes the survival curves to depart from the predicted power laws (see Sec.~\ref{app:billiard_numerics}).}.
This agreement thus confirms the emergence of the universal dynamical behaviors in physical systems.

\section{Discussion}
\label{sec:discussion}
We have established a direct connection between the spectral universality of quantum chaos and the long-time dynamics of first detection under repeated measurements. In the large-system limit, both the survival and first-detection probabilities exhibit universal algebraic decay, with exponents determined solely by the symmetry class of the underlying Hamiltonian, irrespective of its microscopic details.
The generalized quarter-Sinai billiard confirms the predicted
survival exponents for all three symmetry classes.

A natural extension of our theory is to chaotic
Floquet systems where the unitary evolution is generated by Floquet operators~\cite{bukov2015universal}. As detailed in Sec.~\ref{app:circular_ensembles}, we model such evolution by sampling the Floquet operator from circular ensembles~\cite{Haake2018} and reproduce the same universal phenomenon.

An intriguing direction for future research is to explore the quantum-to-classical crossover in first-detection statistics. While a classical trajectory can, in principle, be observed without disturbing its evolution, quantum measurement can fundamentally alter the subsequent dynamics. It is therefore particularly interesting to investigate how the symmetry-dependent universal scaling laws established here evolve as the system approaches the classical limit. The billiard system provides a natural starting point for such investigations, given the well-established quantum-classical correspondence of its underlying Hamiltonian dynamics~\cite{berry1981quantizing,muller2005periodic,ketzmerick2025semiclassical}.

The protocols considered here possess discrete time-translation symmetry. In closed quantum systems, non-periodic driving has been shown to give rise to a rich variety of long-lived nonequilibrium phases of matter, some of which are difficult to realize in Floquet systems~\cite{dumitrescu2018logarithmically,zhao2019FTS,crowley2019topological,Wenwei2020prx,lapierre2020fine,Zhao2021,zhou2026emergent,peng2026moment,wang2026anomalous}.
The effects of non-periodicity in monitored quantum systems, however, remain largely unexplored~\cite{ma2025stable,eckstein2026dynamical}.
In our setting, it would be particularly interesting to investigate how non-periodic protocols, realized for instance by quasiperiodically varying the measurement interval or the target state, affect the symmetry-dependent universal scaling laws established here.

More broadly, first-detection statistics are intimately related to the efficiency of quantum search algorithms. In monitored quantum walks, for instance, the first-detection time of a marked site directly determines the search time~\cite{Kempe2005,Thiel2020dark}.
For searches on complex networks~\cite{Chakraborty2016Search,Chakraborty2017} exhibiting quantum-chaotic spectrum, our results suggest that exceptionally long searches are more likely in symmetry classes with weaker level repulsion. Restarting the walk after a prescribed number of unsuccessful measurements can truncate the tail of the search-time distribution and thereby reduce the mean search time~\cite{Evans2011,Pal2017,Yin2023,Chatterjee2025,Giovanna2025}. It would thus be interesting to investigate how the symmetry class of the search Hamiltonian influences the optimal restart strategy.

It would also be interesting to explore whether new forms of dynamical universality emerge in more general measurement settings, such as monitoring a subspace~\cite{Bourgain2014,DelVecchio2026} or varying the measurement strength~\cite{Wang2026Nonunitarity,Heine2026}. A natural extension concerns continuously monitored open quantum systems, where the waiting time between successive quantum jumps can itself be understood as a first-detection time~\cite{Chia2017Hitting,yamamoto2026exact}, with the no-jump evolution operator playing the role of our survival operator. More generally, the spectral properties and eigenvector overlaps of these nonunitary operators~\cite{Ding2022Geometry} provide a natural connection to non-Hermitian random-matrix theory~\cite{FyodorovSommers2003,Xiao2024HardEdge,Saito2026}.
Exploring these connections can pave the way toward a symmetry-based classification of dynamical universality in monitored quantum systems.

\textit{Acknowledgments.---}%
We thank Kun Ding, Zhenyu Xiao for helpful discussions.
This work is supported
by Quantum Science and Technology-National Science and Technology Major Project
(No. 2024ZD0301800) and
by the National Natural Science
Foundation of China (Grant No. 12474214), and by High-performance Computing Platform of Peking University.
Ruoyu Yin is supported by JSPS KAKENHI Grant No. 26K24522.

\bibliography{apssamp}

\clearpage

\let\addcontentsline\oldaddcontentsline
\cleardoublepage
\onecolumngrid

\begin{center}
\textbf{\large{\textit{Supplementary Material} \\ \smallskip
Emergent Universality of First-Detection Statistics in Quantum-Chaotic Systems}}
\\[1em]
Ranyang Yi$^{1}$,
Ruoyu Yin$^{1,2}$,
Hongzheng Zhao$^{1}$
\\[.1cm]
{\small
$^{1}$\textit{\affA} \\
$^{2}$\textit{\affB} \\
}
(Dated: \today)\\[1cm]
\end{center}

\renewcommand{\thefigure}{S\arabic{figure}}
\setcounter{figure}{0}
\renewcommand{\thesection}{SM\;\arabic{section}}
\setcounter{section}{0}
\renewcommand{\theequation}{S.\arabic{equation}}
\setcounter{equation}{0}
\renewcommand{\thesubsection}{\arabic{subsection}}
\setcounter{section}{0}
\tableofcontents
\setcounter{page}{1}

\section{Perturbative expansion of quasi-dark eigenvalues}
\label{app:perturbation}

In the electrostatic picture of Sec.~\ref{sec:protocol_spectrum},
two nearly coincident charges give rise to an equilibrium point
$\xi$ just inside the unit circle [Fig.~\ref{fig:protocol_overview}(b)].
Here we show why the radial displacement $1-|\xi|$ is quadratic
in the phase separation [Eq.~\eqref{eq:second_order_main}] and
how the remaining charges contribute to this displacement.

\begin{figure}[!t]
    \centering
    \includegraphics[width=0.4\linewidth]{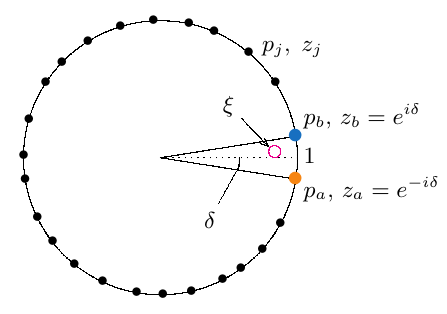}
    \caption{Electrostatic picture of a quasi-dark mode.
    The orange and blue points represent charges of weights
    $p_a$ and $p_b$ at $z_a=e^{-i\delta}$ and $z_b=e^{i\delta}$,
    respectively. The dotted ray through $z=1$ bisects the angle
    $2\delta$ between the charges. The open circle marks the
    equilibrium point $\xi$. The black points denote the background
    charges of weights $p_j$ at $z_j=e^{-i(E_j-E_c)\tau}$, with
    $j\neq a,b$ and $E_c=(E_a+E_b)/2$.}
    \label{fig:appendix_close_pair}
\end{figure}

We start from the secular equation for the bright modes,
Eq.~\eqref{eq:charge_equation_main},
\begin{equation}
    \sum_{k=1}^{D}\frac{p_k}{\xi-z_k}=0,
    \qquad z_k=e^{-iE_k\tau}.
    \label{app:eq:charge_equation}
\end{equation}
Consider two levels $E_a>E_b$ with spacing $\Delta E=E_a-E_b$.
We assume that the corresponding charges are much closer to
each other than to any other charge on the circle. Near the
pair, the two denominators $\xi-z_a$ and $\xi-z_b$ become
small simultaneously. We therefore multiply the secular
equation by $-\prod_j(z_j-\xi)$ and group the terms from
the pair and the background charges separately,
\begin{equation}
    \big[p_a(z_b-\xi)+p_b(z_a-\xi)\big]
    \prod_{k\neq a,b}(z_k-\xi)
    +(z_a-\xi)(z_b-\xi)
    \sum_{j\neq a,b}p_j\prod_{k\neq a,b,j}(z_k-\xi)=0.
    \label{app:eq:polynomial_equation}
\end{equation}
Shifting the energy origin to $E_c=(E_a+E_b)/2$ places the
pair symmetrically about $z=1$,
\begingroup\small\def\qquad{\quad}
\begin{equation}
    z_a=e^{-i\delta},
    \qquad z_b=e^{i\delta},
    \qquad
    \delta=\frac{(E_a-E_b)\tau}{2}
    =\frac{\Delta E\,\tau}{2},
    \qquad |\delta|\ll1.
    \label{app:eq:delta_definition}
\end{equation}
\endgroup
Fig.~\ref{fig:appendix_close_pair} shows the pair in this
rotated frame. The remaining charges, at
$z_k=e^{-i(E_k-E_c)\tau}$ for $k\neq a,b$, provide the
background field.

As $\delta\to0$, both charges and the nearby equilibrium
point approach $z=1$. We thus expand $\xi$ about this point,
\begin{equation}
    \xi=1-C_1\delta-C_2\delta^2+\mathcal{O}(\delta^3).
    \label{app:eq:xi_expansion}
\end{equation}
At $\xi=1$, the two products over the background charges in
Eq.~\eqref{app:eq:polynomial_equation} reduce to
\begin{equation}
    A_{ab}=\prod_{k\neq a,b}(z_k-1),
    \qquad
    B_{j,ab}=\prod_{k\neq a,b,j}(z_k-1).
    \label{app:eq:A_B_definition}
\end{equation}
The background term contains both $z_a-\xi$ and $z_b-\xi$,
each of order $\delta$. Thus only the pair contributes at
first order. Expanding $z_a$ and $z_b$ as
\begin{equation}
    e^{\pm i\delta}=1\pm i\delta-\frac{\delta^2}{2}
    +\mathcal{O}(\delta^3)
    \label{app:eq:phase_expansion}
\end{equation}
and retaining only the linear terms in
Eq.~\eqref{app:eq:polynomial_equation}, we find
\begin{equation}
    \left[(p_a+p_b)C_1+i(p_a-p_b)\right]A_{ab}=0,
\end{equation}
and hence
\begin{equation}
    C_1=-i\frac{p_a-p_b}{p_a+p_b}.
    \label{app:eq:C1}
\end{equation}
Since $C_1$ is purely imaginary, the first-order displacement
$-C_1\delta$ is tangential to the unit circle and leaves
$|\xi|$ unchanged to this order. At second order, however,
the background charges enter through the product
$(z_a-\xi)(z_b-\xi)=(1+C_1^2)\delta^2+\mathcal{O}(\delta^3)$.
With $C_1$ from Eq.~\eqref{app:eq:C1}, the term in square
brackets in Eq.~\eqref{app:eq:polynomial_equation} is also of
order $\delta^2$. We can therefore evaluate both products
over the background charges at $\xi=1$, which gives
\begin{equation}
\begin{aligned}
    \left[
        (p_a+p_b)C_2-\frac{p_a+p_b}{2}
    \right]A_{ab}
    +(1+C_1^2)\sum_{j\neq a,b}p_jB_{j,ab}=0.
\end{aligned}
\label{app:eq:second_order_equation}
\end{equation}
Using $B_{j,ab}/A_{ab}=1/(z_j-1)$ and
$1+C_1^2=4p_ap_b/(p_a+p_b)^2$, we obtain
\begin{equation}
    C_2
    =
    \frac{1}{2}
    -
    \frac{4p_ap_b}{(p_a+p_b)^3}
    \sum_{j\neq a,b}\frac{p_j}{z_j-1}.
    \label{app:eq:C2}
\end{equation}
The first term in $C_2$ gives the displacement $-\delta^2/2$
toward the origin due to the pair alone. The second term
accounts for the background field.

The contribution of a single mode to $S_n$ contains the factor
$|\xi|^{2n}$ [Eq.~\eqref{eq:Sn_spectral}]. Expanding $|\xi|^2$
to second order, we find
\begin{equation}
    |\xi|^2=1-\left(C_2+C_2^*-C_1C_1^*\right)\delta^2
    +\mathcal{O}(\delta^3).
\end{equation}
Only the real part of $C_2$ enters this expression. The key
observation is that $1/(z_j-1)$ has the same real part for
every background charge on the unit circle. Indeed,
\begin{equation}
    \frac{1}{e^{-i\theta}-1}
    =-\frac{1}{2}
    +\frac{i}{2}\cot\left(\frac{\theta}{2}\right),
    \label{app:eq:complex_identity}
\end{equation}
so the real part of the sum in Eq.~\eqref{app:eq:C2} is
\begin{equation}
    \operatorname{Re}\sum_{j\neq a,b}\frac{p_j}{z_j-1}
    =-\frac{1}{2}\sum_{j\neq a,b}p_j
    =\frac{p_a+p_b-1}{2},
    \label{app:eq:ReS1}
\end{equation}
where the last equality follows from $\sum_j p_j=1$.
Using this sum in Eq.~\eqref{app:eq:C2} and the first-order
coefficient $C_1$ in Eq.~\eqref{app:eq:C1}, we find
$C_2+C_2^*-|C_1|^2=4p_ap_b/(p_a+p_b)^3$.
Taking the square root of the expansion for $|\xi|^2$,
we obtain
\begin{equation}
    |\xi|
    =
    1-\frac{2p_ap_b}{(p_a+p_b)^3}\delta^2+\mathcal{O}(\delta^3).
    \label{app:eq:modulus_second_order}
\end{equation}
Although only $p_a$ and $p_b$ appear in
Eq.~\eqref{app:eq:modulus_second_order}, the background charges
enter through their total weight $1-p_a-p_b$. To make their
contribution explicit, we write
\begin{equation}
    |\xi|
    =
    1-
    \Big[
    \underbrace{
    \frac{2p_ap_b(1-p_a-p_b)}{(p_a+p_b)^3}
    }_{\mathrm{(i)}}
    +
    \underbrace{
    \frac{2p_ap_b}{(p_a+p_b)^2}
    }_{\mathrm{(ii)}}
    \Big]\delta^2
    +\mathcal{O}(\delta^3),
    \label{eq:second_order_decomposition}
\end{equation}
where terms (i) and (ii) arise from the background charges
and the neighboring pair, respectively. For $D$ distinct levels
and typical detector weights $p_a,p_b\sim1/D$, term (i) is
$\mathcal{O}(D)$, whereas term (ii) is $\mathcal{O}(1)$.
The background therefore contributes appreciably to the radial
displacement even for a well-isolated pair.

Finally, restoring the energy gap through
$2\delta=\tau|E_a-E_b|$, we recover Eq.~\eqref{eq:second_order_main},
\begin{equation}
    1-|\xi|
    =
    \frac{p_ap_b}{2(p_a+p_b)^3}
    \left[ (E_a-E_b) \tau \right]^2
    +
    \mathcal{O}((\tau |E_a-E_b|)^3).
    \label{app:eq:spacing_radial_relation}
\end{equation}
At fixed detector weights and measurement period, a smaller
energy gap brings $\xi$ closer to the unit circle and gives
rise to a longer-lived quasi-dark mode.

\section{Distribution of quasi-dark eigenvalues}
\label{app:distribution}

Eq.~\eqref{app:eq:spacing_radial_relation} relates the
radial displacement of a quasi-dark mode to the energy gap
and detector weights of a neighboring pair. We now use the
statistics of these quantities to derive the radial density
of states (rDOS) in Eq.~\eqref{eq:general_distribution_main}.

A small energy gap implies a small phase separation.
The converse, however, need not hold. If the spectrum winds
around the unit circle more than once, levels far apart in
energy can also give rise to nearby charges. An analysis based
on neighboring energy gaps alone would then miss the quasi-dark
modes formed by such pairs. We therefore restrict the
measurement period to
\begin{equation}
\tau>0,
\qquad
\tau(E_{\max}-E_{\min})\leq 2\pi,
\label{app:eq:one_winding_condition}
\end{equation}
where $E_{\max}-E_{\min}$ is the bandwidth.
At the upper bound, the two endpoint phases coincide, giving
an exact dark state at $|\xi|=1$.
This restriction is absent in the circular ensembles
considered in Sec.~\ref{app:circular_ensembles}, where we
sample the Floquet operator directly without introducing
$\tau$ as an independent parameter.

\subsection{Level spacing and detector-weight statistics}

We rescale the Hamiltonians so that the normalized energy-level
density of all three Gaussian ensembles approaches the Wigner
semicircle as $D\to\infty$ \cite{Wigner1958},
\begin{equation}
\rho_{\mathrm{sc}}(E)
=
\frac{2}{\pi}\sqrt{1-E^2},
\qquad -1\leq E\leq1.
\label{app:eq:semicircle_density}
\end{equation}
Despite this common global energy-level density, the three
ensembles exhibit distinct local level-spacing statistics.
For the normalized nearest-neighbor spacing $s$, we use the
Wigner surmise~\cite{Guhr1998} of
Eq.~\eqref{eq:wigner_dyson_main},
\begin{equation}
W_\beta(s)=A_\beta s^\beta e^{-B_\beta s^2},
\qquad
s=\frac{\Delta E}{\langle\Delta E\rangle},
\label{app:eq:wigner_dyson}
\end{equation}
where normalization and the condition $\langle s\rangle=1$
determine the coefficients
\begin{equation}
    A_\beta=
    \begin{cases}
        \dfrac{\pi}{2}, & \beta=1,\\[6pt]
        \dfrac{32}{\pi^2}, & \beta=2,\\[6pt]
        \dfrac{2^{18}}{3^6\pi^3}, & \beta=4,
    \end{cases}
    \qquad
    B_\beta=
    \begin{cases}
        \dfrac{\pi}{4}, & \beta=1,\\[6pt]
        \dfrac{4}{\pi}, & \beta=2,\\[6pt]
        \dfrac{64}{9\pi}, & \beta=4.
    \end{cases}
    \label{app:eq:wigner_constants}
\end{equation}
To relate $s$ to the energy gap $\Delta E$, we need the mean
spacing. In the bulk of the spectrum, the local mean spacing is
approximately $1/[D\rho_{\mathrm{sc}}(E)]$. For the analytical
calculation below, we approximate it by the global mean
spacing of $D$ distinct levels in a band of width $2$,
\begin{equation}
\langle\Delta E\rangle\approx\frac{2}{D},
\qquad s\approx\frac{D\Delta E}{2}.
\label{app:eq:mean_spacing}
\end{equation}
Thus, for a given normalized spacing $s$, the corresponding
energy gap $\Delta E$ decreases as $1/D$.

Even at a fixed energy gap $\Delta E$, the radial displacement
varies with the detector weights $p_a$ and $p_b$. Each weight $p$
has mean $1/D$. For the GSE, $p$ is the total detector weight of a Kramers pair, as in Sec.~\ref{sec:ensembles}.
At large $D$, the rescaled weight $y=Dp$ has unit mean
and follows the $D$-independent generalized Porter-Thomas
distribution~\cite{Guhr1998},
\begin{equation}
    f_\beta(y)
    =
    \frac{(\beta/2)^{\beta/2}}{\Gamma(\beta/2)}
    y^{\beta/2-1}e^{-\beta y/2}.
    \label{app:eq:rescaled_porter_thomas}
\end{equation}
The eigenvalues and eigenvectors of the Gaussian ensembles are
statistically independent. We can therefore first obtain the
distribution of $|\xi|$ at fixed detector weights and then
average over the weights. At large $D$, the two rescaled weights
$y_a$ and $y_b$ are approximately independent, so we use the
product of their densities in Eq.~\eqref{app:eq:rescaled_porter_thomas}.

\subsection{Radial density of states}

Writing $x=1-|\xi|$ for the radial displacement, we use
$\Delta E\approx 2s/D$ in Eq.~\eqref{app:eq:spacing_radial_relation}
to relate $x$ directly to the normalized spacing,
\begin{equation}
    x\approx\frac{2\tau^2}{D}\,g\,s^2,
    \qquad g=\frac{y_ay_b}{(y_a+y_b)^3}.
    \label{app:eq:x_spacing_relation}
\end{equation}
All the dependence on the detector weights enters through $g$.
At fixed $g$, the spacing $s$ is thus proportional to $\sqrt{x}$.
Changing variables from $s$ to $|\xi|$ in the Wigner surmise
of Eq.~\eqref{app:eq:wigner_dyson} gives the conditional
rDOS,
\begin{equation}
    P_\beta(|\xi|\mid g)
    =W_\beta(s)\left|\frac{ds}{dx}\right|
    =W_\beta(s)\frac{s}{2x},
    \qquad s=\sqrt{\frac{Dx}{2\tau^2g}}.
    \label{app:eq:conditional_distribution}
\end{equation}
The factor $s^\beta$ in the Wigner surmise and the Jacobian
$s/(2x)$ together yield a factor $x^{(\beta-1)/2}$.
Pairs with different detector weights can contribute at the same
radius. Averaging over $y_a,y_b>0$ gives the rDOS,
\begin{equation}
    P_\beta(|\xi|)
    =\iint P_\beta(|\xi|\mid g)
    f_\beta(y_a)f_\beta(y_b)\,dy_a\,dy_b.
    \label{app:eq:total_probability}
\end{equation}
We can evaluate this integral analytically. To this end,
we separate the total rescaled weight $v=y_a+y_b$ from the
imbalance $w=(y_a-y_b)/(2\sqrt{y_ay_b})$. This choice makes
$1/g$ quadratic in $w$,
\begin{equation}
    g=\frac{1}{4v(1+w^2)},
    \qquad
    dy_a\,dy_b=\frac{v\,dv\,dw}{2(1+w^2)^{3/2}}.
    \label{app:eq:weight_transform}
\end{equation}
With this change of variables, the average over detector weights in Eq.~\eqref{app:eq:total_probability} becomes
\begin{equation}
    P_\beta(|\xi|)
    =
    \frac{A_\beta\beta^\beta D^{(\beta+1)/2}x^{(\beta-1)/2}}
    {2^{(3\beta-1)/2}\tau^{\beta+1}[\Gamma(\beta/2)]^2}
    \int_0^\infty v^{(3\beta-1)/2}e^{-(\beta/2+\lambda)v}
    \left[\int_{-\infty}^\infty e^{-\lambda v w^2}\,dw\right]dv,
    \label{app:eq:weight_integral}
\end{equation}
where $\lambda=2DB_\beta x/\tau^2$. At fixed $v$, the integral
over the imbalance $w$ is now Gaussian,
\begin{equation}
    \int_{-\infty}^{\infty}e^{-\lambda v w^2}\,dw
    =\sqrt{\frac{\pi}{\lambda v}}.
    \label{app:eq:gaussian_integral}
\end{equation}
Since $\lambda$ is proportional to $x$, averaging over the
imbalance contributes an additional factor $x^{-1/2}$.
Together with the factor $x^{(\beta-1)/2}$ from the spacing
statistics, this gives the power $x^{\beta/2-1}$.
The remaining integral over the total weight $v$ yields
\begin{equation}
    \int_0^\infty v^{3\beta/2-1}e^{-(\beta/2+\lambda)v}\,dv
    =\frac{\Gamma(3\beta/2)}{(\beta/2+\lambda)^{3\beta/2}}.
    \label{app:eq:total_weight_integral}
\end{equation}
Combining the two integrals and using the prefactor
$\mathcal C_\beta$ in Eq.~\eqref{eq:radial_prefactor_main},
we recover Eq.~\eqref{eq:general_distribution_main},
\begin{equation}
\begin{aligned}
    P_\beta(|\xi|)=
    \frac{\mathcal C_\beta}{\tau^\beta}\,
    D^{\beta/2}(1-|\xi|)^{\beta/2-1}\times
    \left[\beta+\frac{4DB_\beta}{\tau^2}(1-|\xi|)\right]^{-3\beta/2}.
\end{aligned}
\label{app:eq:general_distribution_tau}
\end{equation}
In the thermodynamic limit, this density satisfies
$\lim_{D\to\infty}\int_0^1 P_\beta(|\xi|)\,d|\xi|=1$.

The three symmetry classes differ most clearly near the unit
circle. Writing $x=1-|\xi|$ as before, we find for
$\beta=1,2,4$, respectively,
\begin{align}
    P_{\mathrm{GOE}}(|\xi|)
    &=\frac{\sqrt{\pi D}}{2\tau\sqrt{x}}
    \left[1+\frac{\pi Dx}{\tau^2}\right]^{-3/2},
    \label{app:eq:GOE_distribution}
    \\
    P_{\mathrm{GUE}}(|\xi|)
    &=\frac{16D}{\pi\tau^2}
    \left[1+\frac{8Dx}{\pi\tau^2}\right]^{-3},
    \label{app:eq:GUE_distribution}
    \\
    P_{\mathrm{GSE}}(|\xi|)
    &=\frac{5\times 2^{26}D^2x}{3^4\pi^2\tau^4}
    \left[4+\frac{2^8Dx}{3^2\pi\tau^2}\right]^{-6}.
    \label{app:eq:GSE_distribution}
\end{align}
As $|\xi|\to1$ at fixed $D$ and $\tau$, the factor
$[\beta+4DB_\beta x/\tau^2]^{-3\beta/2}$ in
Eq.~\eqref{app:eq:general_distribution_tau} approaches
$\beta^{-3\beta/2}$. The power of $x$ found above therefore
determines the asymptotic behavior of the rDOS
[Eq.~\eqref{eq:edge_behavior_main}],
\begin{equation}
    P_\beta(|\xi|)\propto(1-|\xi|)^{\beta/2-1},
    \qquad |\xi|\to1.
    \label{app:eq:edge_behavior}
\end{equation}
The rDOS diverges for the GOE, approaches a nonzero constant
for the GUE, and vanishes linearly for the GSE. Stronger level
repulsion suppresses the small gaps that produce these
long-lived modes. In Sec.~\ref{app:intermediate_dynamics},
we show how the resulting behavior of the rDOS near the unit
circle gives rise to the long-time decay
$\overline{S_n}-\overline{S_\infty}\propto n^{-\beta/2}$.

\section{Early-time survival dynamics from the quantum renewal equation}
\label{app:early_dynamics}
\label{app:quantum_renewal}
\label{app:early_assumptions}
\label{app:haar_transition}
\label{app:early_kernel}
\label{app:early_semicircle}

At early times, the survival curves nearly coincide for all
three ensembles [inset of Fig.~\ref{fig:result}(a)]. In this
regime, interference between bright modes still contributes
to Eq.~\eqref{eq:Sn_spectral}, so the rDOS alone does
not determine $\overline{S_n}$. To derive the common decay
coefficient $\alpha_0(\tau)$ in Eq.~\eqref{eq:early_linear_main},
we calculate the mean first-detection probability $\overline{F_n}$.

In the random-matrix simulations of Sec.~\ref{sec:dynamics},
we average $F_n$ over Hamiltonians for a given pair of
initial and detection states. By ensemble invariance, the
energy eigenbasis is randomly oriented relative to these
two states. Thus, averaging over Hamiltonians samples both
the energy levels and the overlaps of the two states with
the energy eigenstates.
In the analytical calculations that follow, we average
over the initial and detection states independently.

Let $\phi_n=\langle\psi_d|U(\tau)\hat{\vartheta}^{\,n-1}
|\psi_{\mathrm{in}}\rangle$ denote the first-detection
amplitude, so that $F_n=|\phi_n|^2$. To relate $\phi_n$ to the
unitary evolution without intervening measurements, we write
$U=U(\tau)$ and introduce the transition and return amplitudes
\begin{equation}
    u_m=\langle\psi_d|U^m|\psi_{\mathrm{in}}\rangle,
    \qquad
    q_m=\langle\psi_d|U^m|\psi_d\rangle.
    \label{app:eq:u_n_definition}
\end{equation}
To extract $\phi_n$ from $u_n$, we subtract the contributions of all earlier first detections.
For each $j<n$, the corresponding amplitude is the product of $\phi_j$ and the unitary return amplitude $q_{n-j}$ for the remaining $n-j$ steps.
This gives the quantum renewal equation~\cite{Friedman2017},
\begin{equation}
    \phi_n=u_n-\sum_{j=1}^{n-1}q_{n-j}\phi_j.
    \label{app:eq:renewal_equation}
\end{equation}
Iterating Eq.~\eqref{app:eq:renewal_equation} separates the
dependence on the initial state from the return amplitudes,
\begin{equation}
    \phi_n=\sum_{j=1}^{n}h_{n-j}u_j,
    \label{app:eq:phi_h_representation}
\end{equation}
where $h_{n-j}$ is the coefficient of $u_j$. Substituting this
expansion into Eq.~\eqref{app:eq:renewal_equation} and collecting
the terms proportional to each $u_j$ gives
\begin{equation}
    h_0=1,\qquad
    h_n=-\sum_{j=1}^{n}q_jh_{n-j},
    \qquad n\geq1.
    \label{app:eq:h_recursion}
\end{equation}
Thus, for a given Hamiltonian and detection state, the return
amplitudes $q_m$ fix all the $h_j$. Only the transition
amplitudes $u_j$ depend on the initial state.

We can therefore perform the initial-state average of $F_n$
first, keeping the Hamiltonian and detection state fixed.
We sample the initial state uniformly on the unit sphere
of the full $D$-dimensional space
(real for the GOE, complex for the GUE). For the GSE, we take
the same average in the effective $D$-dimensional space defined
in Sec.~\ref{sec:ensembles}.

Taking the squared modulus of Eq.~\eqref{app:eq:phi_h_representation}
shows that we need only the averages of $u_m u_l^*$.
By Eq.~\eqref{app:eq:u_n_definition}, each product contains the
projector $|\psi_{\mathrm{in}}\rangle\langle\psi_{\mathrm{in}}|$
between $U^m$ and $(U^\dagger)^l$. Replacing this projector
by its mean $\mathbf{1}/D$ and using unitarity, we obtain
\begin{equation}
    \bigl\langle u_m u_l^*\bigr\rangle_{\mathrm{in}}
    =\frac{q_{m-l}}{D},
    \label{app:eq:u_covariance_largeD}
\end{equation}
where $\langle\cdot\rangle_{\mathrm{in}}$ denotes
the initial-state average and $q_{-m}=q_m^*$.
The coefficients $h_j$ in Eq.~\eqref{app:eq:h_recursion}
are unchanged by this average. Eq.~\eqref{app:eq:phi_h_representation}
therefore gives the exact result
\begin{equation}
    D\langle F_n\rangle_{\mathrm{in}}
    =\sum_{j,k=1}^{n}h_{n-j}h_{n-k}^*q_{j-k}.
    \label{app:eq:f_n_definition}
\end{equation}
Most terms in this double sum cancel when we compare two
successive measurements. Indeed, shifting both indices by one
in the terms with $j,k\geq2$ at step $n+1$ reproduces the
entire sum at step $n$. Only the terms with $j=1$ or $k=1$
remain in the difference,
\begin{equation}
    D\bigl(\langle F_{n+1}\rangle_{\mathrm{in}}
    -\langle F_n\rangle_{\mathrm{in}}\bigr)
    =|h_n|^2+2\operatorname{Re}
    \left[h_n^*\sum_{j=1}^{n}q_jh_{n-j}\right]
    =-|h_n|^2,
\end{equation}
where the last equality follows from the recursion for $h_n$
in Eq.~\eqref{app:eq:h_recursion}. Since
$D\langle F_1\rangle_{\mathrm{in}}=1$, summing these
differences from step $1$ to step $n-1$ yields
\begin{equation}
    D\langle F_n\rangle_{\mathrm{in}}
    =1-\sum_{m=1}^{n-1}|h_m|^2.
    \label{app:eq:Fn_initial_average}
\end{equation}
Averaging the first-detection probability in
Eq.~\eqref{app:eq:Fn_initial_average} over the energies
and the detection state gives
\begin{equation}
    D\overline{F_n}
    =1-\sum_{m=1}^{n-1}\overline{|h_m|^2}.
    \label{app:eq:scaled_first_detection}
\end{equation}
The decrease in $D\overline{F_n}$ from step $n$ to $n+1$ is
thus $\overline{|h_n|^2}$. Once successive terms become small,
the accumulated sum in Eq.~\eqref{app:eq:scaled_first_detection}
sets the height of the early-time plateau in
Fig.~\ref{fig:result}(b). To evaluate this sum, we turn to
the return amplitudes $q_m$ in Eq.~\eqref{app:eq:h_recursion}.

In the energy basis, $q_m=\sum_{k=1}^{D}p_k e^{-im\tau E_k}$,
where $p_k$ is the detector weight at energy $E_k$.
For the GSE, $p_k$ includes both Kramers partners, as in
Sec.~\ref{sec:ensembles}.
At fixed energies, each $p_k$ has mean $1/D$, so the mean of
$q_m$ is $D^{-1}\operatorname{Tr}U^m$. Fluctuations about this
mean are of order $D^{-1/2}$ and can be neglected to leading
order.
At fixed $m$ and $\tau$, the normalized trace
approaches the Fourier moment of the global energy-level density at large $D$.
For the Wigner semicircle of Eq.~\eqref{app:eq:semicircle_density},
normalized to unit area on $[-1,1]$, the return amplitudes for
$m\geq1$ and $0<\tau\leq\pi$ are therefore given by
\begin{equation}
    q_m\xrightarrow[D\to\infty]{}
    \int_{-1}^{1}\rho_{\mathrm{sc}}(E)e^{-im\tau E}\,dE
    =\frac{2J_1(m\tau)}{m\tau},
    \label{app:eq:g_m_bessel}
\end{equation}
where $J_1$ is the Bessel function of the first kind
of order one.
The zeroth return amplitude is $q_0=1$.
We denote by $h_m(\tau)$ the coefficients obtained by inserting
these limiting return amplitudes into
Eq.~\eqref{app:eq:h_recursion}. Since the three ensembles
share the same semicircular energy-level density, the
coefficients are independent of the symmetry class. To leading order,
Eq.~\eqref{app:eq:scaled_first_detection} then gives
\begin{equation}
    \begin{aligned}
        D\overline{F_n}
        \simeq 1-\sum_{m=1}^{n-1}|h_m(\tau)|^2,\qquad
        \alpha_0(\tau)
        =1-\sum_{m=1}^{\infty}|h_m(\tau)|^2.
    \end{aligned}
    \label{app:eq:alpha0}
\end{equation}
Here we take the large-$D$ limit before evaluating the infinite
sum. For $1\ll n\ll D$, the partial sum has nearly converged,
so $\overline{F_n}\simeq\alpha_0(\tau)/D$. Each measurement
therefore reduces $\overline{S_n}$ by nearly the same amount.
Summing Eq.~\eqref{eq:first_detection_main} recovers the linear
decay in Eq.~\eqref{eq:early_linear_main}.

\begin{figure}[h]
    \centering
    \includegraphics[width=0.5\linewidth]
        {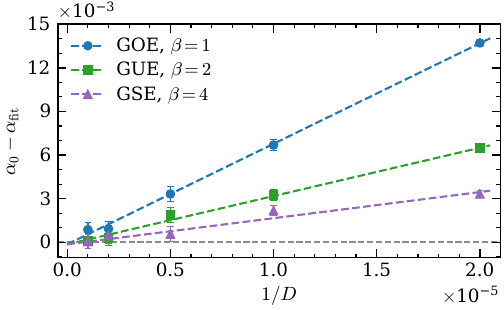}
   
    \caption{Difference $\alpha_0(\pi)-\alpha_{\mathrm{fit}}$
    between the large-$D$ prediction and the fitted coefficients
    in Fig.~\ref{fig:result}(c). For $D\geq5\times10^4$, the
    difference is approximately linear in $1/D$ for all three
    ensembles. Dashed lines show linear fits.}
    \label{fig:early_slope_bias}
\end{figure}

The measurement period, however, enters $q_m$ explicitly.
To illustrate how $\alpha_0(\tau)$ varies with $\tau$, we
evaluate Eq.~\eqref{app:eq:alpha0} at intervals of $\pi/4$.
\[
    \begin{array}{c|cccc}
        \tau & \pi/4 & \pi/2 & 3\pi/4 & \pi \\
        \hline
        \alpha_0(\tau) & 0.1139 & 0.3533 & 0.6392 & 0.9435
    \end{array}
\]
The period $\tau=2\pi/(E_{\max}-E_{\min})$ used in the
simulations tends to $\pi$ as $D\to\infty$. We therefore
compare $\alpha_0(\pi)\simeq0.9435$ with the fitted coefficients
$\alpha_{\mathrm{fit}}$ in Fig.~\ref{fig:result}(c).
For $D\geq5\times10^4$, the difference
$\alpha_0(\pi)-\alpha_{\mathrm{fit}}$ varies approximately
linearly with $1/D$ [Fig.~\ref{fig:early_slope_bias}].
The corresponding deviation of $\alpha_{\mathrm{fit}}n/D$
from the linear term in Eq.~\eqref{eq:early_linear_main}
is of order $n/D^2$. 

\section{Long-time dynamics from the survival spectrum}
\label{app:intermediate_dynamics}

At long times, the survival curves in
Fig.~\ref{fig:result}(a) separate as quasi-dark modes come to
dominate the dynamics. The rDOS counts modes of a given
modulus, whereas $S_n$ also depends on their weights and
mutual interference. Here we show how to account for both
effects in deriving Eq.~\eqref{eq:survival_integral_main}.

\begin{figure}[h]
    \centering
    \includegraphics[width=0.5\linewidth]{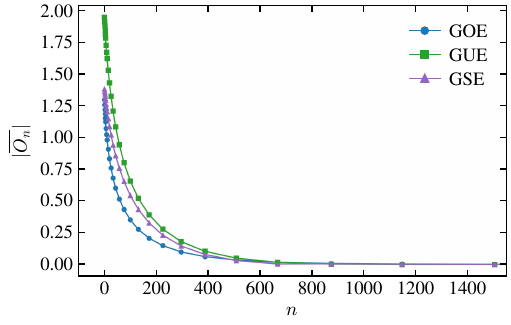}
    \caption{Suppression of interference upon ensemble averaging.
    We plot $|\overline{O_n}|$ from
    Eq.~\eqref{app:eq:offdiagonal_contribution} for $D=1000$ and
    $10^5$ independent realizations. Blue, green, and purple denote
    the GOE, GUE, and GSE, respectively. The decrease of
    $|\overline{O_n}|$ in all three ensembles supports the
    diagonal approximation at long times.}
    \label{fig:offdiag_dephasing}
\end{figure}

We first separate the diagonal and interference terms in
the spectral decomposition of $S_n$ [Eq.~\eqref{eq:Sn_spectral}],
\begin{equation}
    \begin{aligned}
    S_n-S_\infty&=\sum_\mu |c_\mu|^2|\xi_\mu|^{2n}+O_n,\\
    O_n&=\sum_{\mu\ne\nu}
    c_\mu^*c_\nu\,(\xi_\mu^*\xi_\nu)^n
    \langle\xi_\mu^R|\xi_\nu^R\rangle,
    \end{aligned}
    \label{app:eq:offdiagonal_contribution}
\end{equation}
where both sums run over the bright eigenvalues.
In the interference term $O_n$, the factor $(\xi_\mu^*\xi_\nu)^n$
carries the relative phase $n(\arg\xi_\nu-\arg\xi_\mu)$.
As $n$ grows, this phase varies widely across realizations,
so the interference terms largely cancel upon ensemble averaging
[Fig.~\ref{fig:offdiag_dephasing}]. We therefore retain the
diagonal contribution at long times,
\begin{equation}
    \overline{S_n}-\overline{S_\infty}
    \approx\overline{\sum_\mu |c_\mu|^2|\xi_\mu|^{2n}}.
    \label{app:eq:diagonal_survival}
\end{equation}
The diagonal sum still weights each mode by
$|c_\mu|^2=|\langle\xi_\mu^L|\psi_{\mathrm{in}}\rangle|^2/|\eta_\mu|^2$,
where $\eta_\mu=\langle\xi_\mu^L|\xi_\mu^R\rangle$ is the
overlap between its left and right eigenvectors. At fixed
Hamiltonian and detection state, only the numerator depends
on the initial state. Using the mean projector $\mathbf{1}/D$
from Sec.~\ref{app:early_dynamics} and the unit norm of the
left eigenvectors, we obtain
\begin{equation}
    \bigl\langle
    |\langle\xi_\mu^L|\psi_{\mathrm{in}}\rangle|^2
    \bigr\rangle_{\mathrm{in}}
    =
    \left\langle\xi_\mu^L\left|
    \frac{\mathbf{1}}{D}
    \right|\xi_\mu^L\right\rangle
    =\frac{1}{D}.
    \label{app:eq:left_initial_overlap}
\end{equation}
After the initial-state average, mode $\mu$ thus carries
weight $1/(D|\eta_\mu|^2)$. Writing $r=|\xi|$, we include
these weights in the rDOS of
Eq.~\eqref{eq:radial_distribution_main} to obtain
\begin{equation}
    P_\beta^{\mathrm{eff}}(r)
    =\frac{1}{D}\,
    \overline{\sum_{0<|\xi_\mu|<1}
    \frac{\delta(r-|\xi_\mu|)}{|\eta_\mu|^2}}.
    \label{app:eq:effective_radial_density}
\end{equation}
With this weighted rDOS, the diagonal sum in
Eq.~\eqref{app:eq:diagonal_survival} becomes
\begin{equation}
    \overline{S_n}-\overline{S_\infty}
    \approx\int_0^1 r^{2n}P_\beta^{\mathrm{eff}}(r)\,dr.
    \label{app:eq:weighted_survival_integral}
\end{equation}
As $n$ grows, the factor $r^{2n}$ suppresses modes away from
the unit circle. To extract the decay exponent, we must
therefore determine whether $|\eta_\mu|^{-2}$ changes the
power of $1-r$ derived in Sec.~\ref{app:distribution}.
To calculate this overlap, we project the detection state
onto each eigenspace of $U(\tau)$ and normalize the projection,
$|\chi_k\rangle=\hat{\Pi}_k|\psi_d\rangle/\sqrt{p_k}$.
For a nonzero bright eigenvalue $\xi$, we write
$z_k=e^{-iE_k\tau}$ and $b_k=\sqrt{p_k}/(z_k-\xi)$.
In this basis, the unnormalized eigenvectors are~\cite{Liu2022driving}
\begin{equation}
    |\tilde\xi^R\rangle=\sum_k b_k|\chi_k\rangle,
    \qquad
    \langle\tilde\xi^L|=-\sum_k z_kb_k\langle\chi_k|.
    \label{app:eq:eta_sector}
\end{equation}
The states $|\chi_k\rangle$ are orthonormal and $|z_k|=1$,
so each eigenvector has squared norm $\sum_k|b_k|^2$. Hence
\begin{equation}
    |\eta(\xi)|
    =\frac{\left|\sum_k z_k b_k^2\right|}{\sum_k|b_k|^2}.
    \label{app:eq:eta_general}
\end{equation}
Consider first a pair of neighboring eigenphases separated by
$2\delta$. In the rotated frame of Sec.~\ref{app:perturbation},
the first-order displacement in Eq.~\eqref{app:eq:C1} gives
\begin{align}
    z_a-\xi
    &=-\frac{2ip_a}{p_a+p_b}\delta+\mathcal{O}(\delta^2),
    \label{app:eq:eta_denominator_a}
    \\
    z_b-\xi
    &=\frac{2ip_b}{p_a+p_b}\delta+\mathcal{O}(\delta^2).
    \label{app:eq:eta_denominator_b}
\end{align}
As $\delta\to0$ at fixed $p_a,p_b$, both denominators vanish.
If the other eigenphases remain separated from the pair, the
terms from $a$ and $b$ dominate both sums in
Eq.~\eqref{app:eq:eta_general}. To leading order, $b_a$ and
$b_b$ are purely imaginary and $z_a,z_b\to1$. The two terms
in the numerator thus add with the same phase, giving
$|\eta|\to1$.

The average in Sec.~\ref{app:distribution} also includes
pairs with very unequal detector weights. 
Consider the limit
$p_a\to0$ with all other eigenphases separated from $z_a$.
At $\xi=z_a$, the remaining terms in
Eq.~\eqref{eq:charge_equation_main} have a finite nonzero
sum. Balancing $p_a/(\xi-z_a)$ against this sum gives
$|z_a-\xi|\propto p_a$. In this case, the term from $a$
alone dominates both sums in Eq.~\eqref{app:eq:eta_general},
again giving $|\eta|\to1$.

\begin{figure*}[t]
    \centering
    \includegraphics[width=\textwidth]{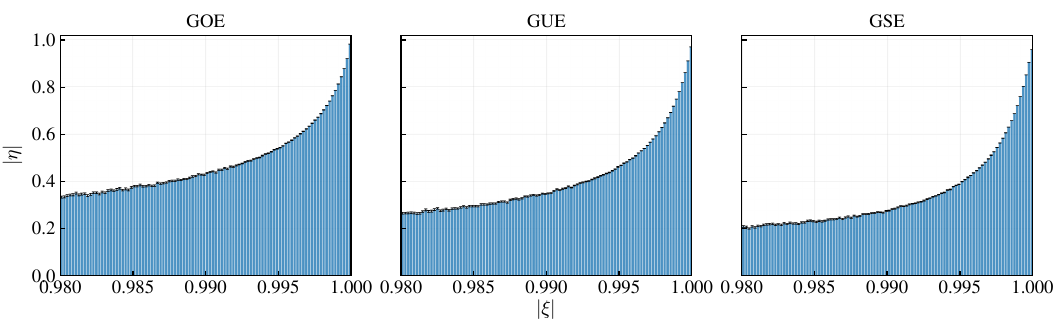}
    \caption{Mean magnitude of the left--right eigenvector
    overlap $|\eta|$ as a function of $|\xi|$ at $D=1000$ for
    the GOE, GUE, and GSE (from left to right). Data are binned
    in $|\xi|$. Error bars show the standard error over
    random-matrix realizations. In all three ensembles,
    the mean approaches unity as $|\xi|\to1$.}
    \label{fig:eta_radial_data}
\end{figure*}

In both limits, $|\eta_\mu|\to1$, consistent with the mean
magnitude of the overlap shown in Fig.~\ref{fig:eta_radial_data}.
The weight factor $|\eta_\mu|^{-2}$ thus approaches unity for
these modes. To leading order near $r=1$, we can therefore
replace $P_\beta^{\mathrm{eff}}(r)$ by $P_\beta(r)$ in
Eq.~\eqref{app:eq:weighted_survival_integral}, recovering
Eq.~\eqref{eq:survival_integral_main}.

We can now determine when the asymptotic form of the rDOS governs the decay. For $x=1-r\ll1$, the factor
$r^{2n}\approx e^{-2nx}$ restricts the dominant contribution
to $x$ of order $1/(2n)$ or smaller. For measurement periods
satisfying Eq.~\eqref{app:eq:one_winding_condition}, the
asymptotic form of Eq.~\eqref{app:eq:general_distribution_tau}
applies for $x\ll x_c$, where $x_c=\beta\tau^2/(4DB_\beta)$.
Requiring $1/(2n)$ to be small compared with both unity and
$x_c$ gives
\begin{equation}
    n\gg\max\left\{1,\frac{2DB_\beta}{\beta\tau^2}\right\}.
    \label{app:eq:intermediate_time_condition}
\end{equation}
At fixed $\tau$, this gives the condition $n\gg D$ in
Eq.~\eqref{eq:survival_integral_main}.
In this regime, the rDOS takes the form
$P_\beta(1-x)\propto D^{\beta/2}x^{\beta/2-1}$ at fixed
$\tau$. Since $e^{-2nx}$ suppresses contributions from large
$nx$, we can extend the upper limit of the integral over $x$
to infinity. Using
$\int_0^\infty e^{-2nx}x^{\beta/2-1}\,dx
=\Gamma(\beta/2)/(2n)^{\beta/2}$, we obtain
\begin{equation}
    \overline{S_n}-\overline{S_\infty}
    \propto(n/D)^{-\beta/2}.
    \label{app:eq:power_law_decay}
\end{equation}
For first detection, taking the difference $F_n=S_{n-1}-S_n$
in Eq.~\eqref{eq:first_detection_main} introduces a factor
$1-r^2\approx2x$ into the integrand for step $n-1$. This extra
power of $x$ gives one additional power of $1/n$. Hence
$\overline{F_n}\propto D^{-1}(n/D)^{-1-\beta/2}$,
as stated in Eq.~\eqref{eq:power_law_main}.

\section{Numerical methods for the billiard model}
\label{app:billiard_numerics}

The survival curves in Fig.~\ref{fig:billiard_survival} are
obtained from a low-energy window of the generalized
quarter-Sinai billiard. Here we describe how we discretize the
Hamiltonians of Sec.~\ref{sec:physical_models} and verify that
the retained levels exhibit the expected spacing statistics.
We then use the full spectrum on a coarser grid to assess how
the choice of energy window affects $S_n$.

\subsection{Lattice Hamiltonians and level statistics}
\label{app:billiard_discretization}
\label{sec:billiard_spacing}

\begin{figure}[h]
    \centering
    \includegraphics[width=0.5\linewidth]{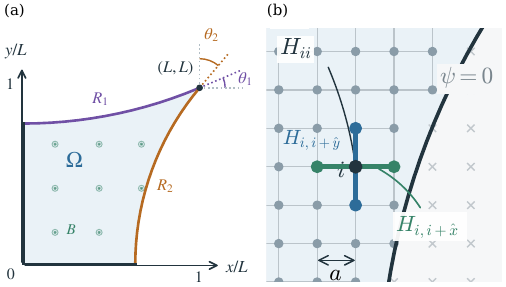}
    \caption{Geometry and lattice discretization of the generalized
    quarter-Sinai billiard. (a) Two straight walls and two concave
    circular arcs of radii $R_1$ and $R_2$ bound the shaded domain
    $\Omega$. Dotted lines show the tangents at $(L,L)$ and the
    horizontal and vertical reference directions for $\theta_1$
    and $\theta_2$, respectively. Circled dots indicate the uniform
    perpendicular magnetic field $B$. (b) A coarse square grid of
    spacing $a$ near the right arc. Filled circles mark the retained
    sites. Crosses mark sites outside $\Omega$, where the wavefunction
    vanishes. The on-site element $H_{ii}$ and forward hopping
    elements $H_{i,i+\hat x}$ and $H_{i,i+\hat y}$ are given by
    Eq.~\eqref{eq:billiard_lattice} for the GOE and GUE and by
    Eq.~\eqref{eq:billiard_rashba_lattice} for the GSE.}
    \label{fig:billiard_geometry_grid}
\end{figure}

The billiard domain $\Omega$ lies inside a square of side $L$
[Fig.~\ref{fig:billiard_geometry_grid}(a)]. The two straight walls
meet at $(0,0)$, while the upper arc ($\nu=1$) and the right arc
($\nu=2$) meet at $(L,L)$. At this corner, the tangents to the
two arcs make angles $\theta_1=0.4$ and $\theta_2=0.7$ radians
with the horizontal and vertical, respectively. These angles
fix the centers and radii of the two circles,
\begin{equation}
    \begin{aligned}
        \mathbf C_1/L=(0,\,1+\cot\theta_1),\;\;\; 
        \mathbf C_2/L=(1+\cot\theta_2,\,0),\;\;\; 
        R_\nu/L=1/\sin\theta_\nu,\qquad \nu=1,2.
    \end{aligned}
    \label{eq:billiard_geometry}
\end{equation}
The billiard domain $\Omega$ is the part of the square
$0<x,y<L$ outside both circles.

For the GOE and GUE, we discretize the orbital Hamiltonian
in Eq.~\eqref{eq:billiard_continuum}. We set $\mathbf A=0$
for the GOE. To realize the GUE, we break time-reversal
symmetry by applying a uniform perpendicular field $B$
and use the Landau gauge $\mathbf A(\mathbf r)=(-By,0)$.
We set the dimensionless magnetic flux to
$|qB|\mathcal A/(2\pi)=0.5$, where $\mathcal A$ is the
billiard area, and measure energies in units of $E_L=1/(2mL^2)$.

On the square grid of spacing $a$ in
Fig.~\ref{fig:billiard_geometry_grid}(b), we retain only sites
$i$ at positions $\mathbf r_i=(x_i,y_i)$ inside $\Omega$.
The on-site and forward nearest-neighbor matrix elements are
\begin{equation}
    \begin{aligned}
        H_{ii}=4t,\;\;\; 
        H_{i,i+\hat x}=-t\exp(iqBy_i a),\;\;\;  
        H_{i,i+\hat y}=-t,
    \end{aligned}
    \label{eq:billiard_lattice}
\end{equation}
where $t=1/(2ma^2)$ and $H_{ji}=H_{ij}^*$. The hopping phase
comes from the line integral of $\mathbf A$ along the link, which
makes the discretization gauge covariant~\cite{GovernaleUngarelli1998}.
For the GSE, we set $B=0$ and include the Rashba term
in Eq.~\eqref{eq:billiard_spin_orbit} with
$\alpha_{\mathrm{SO}}=16/L$.
Discretizing $H+V$ with centered differences for $p_x$ and $p_y$
gives the on-site and forward hopping blocks
\begin{equation}
    \begin{aligned}
    H_{ii}=4tI_2,\;\;\; 
        H_{i,i+\hat x}=-tI_2+ic\sigma_y,\;\;\; 
        H_{i,i+\hat y}=-tI_2-ic\sigma_x,
    \end{aligned}
    \label{eq:billiard_rashba_lattice}
\end{equation}
where $c=\alpha_{\mathrm{SO}}/(2ma)$, $I_2$ is the identity in
spin space, and $H_{ji}=H_{ij}^\dagger$. The Rashba hopping
preserves spin-$1/2$ time-reversal symmetry, so the lattice
spectrum has Kramers pairs.
For all three Hamiltonians, we impose the boundary condition
by setting $\psi_j=0$ at every site $j$ outside $\Omega$.
Thus, when a site $i$ inside the billiard has a neighbor $j$
outside, the hopping term $H_{ij}\psi_j$ vanishes while
$H_{ii}$ remains unchanged.

Since the predicted decay exponents depend on level repulsion,
we examine the level spacings in the energy windows used for
Fig.~\ref{fig:billiard_survival} at $L/a=2000$. To account for
the variation of the mean spacing with energy, we unfold each
spectrum and express the spacings in units of the local
mean~\cite{Guhr1998,Gomez2002}.
We define the counting function $N(E)$ as the number of levels
with energy not exceeding $E$, counting each Kramers pair once
for the GSE. We fit its smooth trend over the selected window
by a monotone cubic polynomial $\overline N_3(\varepsilon)$,
where $\varepsilon=E/E_L$, and map each level to
$\overline N_3(\varepsilon_j)$. The resulting spacings are
normalized to unit mean,
\begin{equation}
    \begin{aligned}
        &\delta_j=\overline N_3(\varepsilon_{j+1})
                  -\overline N_3(\varepsilon_j),\\
        &s_j=\delta_j/\langle\delta\rangle,
        \qquad \langle s\rangle=1.
    \end{aligned}
    \label{eq:billiard_unfolded_spacing}
\end{equation}
\begin{figure}[t]
    \centering
    \includegraphics[width=0.5\linewidth]{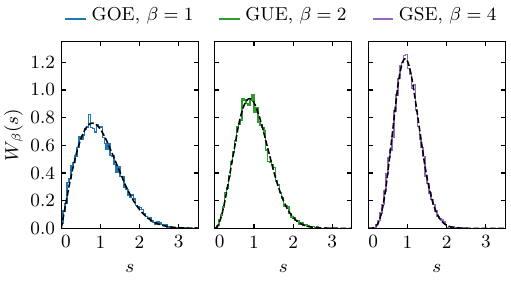}
    \caption{Unfolded level-spacing distributions of the billiard
    in the energy windows used for Fig.~\ref{fig:billiard_survival}
    at $L/a=2000$. From left to right, the histograms agree with
    the Wigner surmises (black dashed curves) in
    Eq.~\eqref{eq:wigner_dyson_main} for the GOE ($\beta=1$),
    GUE ($\beta=2$), and GSE ($\beta=4$), respectively.}
    \label{fig:billiard_spacing}
\end{figure}
The agreement with the Wigner surmises in
Fig.~\ref{fig:billiard_spacing} confirms that the retained
levels exhibit the expected repulsion in all three symmetry
classes. For the dynamics, however, we use the original
eigenenergies of each lattice Hamiltonian, since unfolding
would change the phases $e^{-iE_k\tau}$.

\subsection{Energy-window projection and full-spectrum benchmark}
\label{app:billiard_window}
\label{app:billiard_window_validation}

The initial and detection states in the inset of
Fig.~\ref{fig:billiard_survival} are localized Gaussian packets.
For a packet centered at $\mathbf r_c$, the amplitude is
\begin{equation}
    \langle\mathbf r|\psi_c\rangle
    \propto
    \exp\!\left[-\frac{|\mathbf r-\mathbf r_c|^2}{4\sigma^2}\right].
    \label{eq:billiard_gaussians}
\end{equation}
We normalize each packet over the retained grid sites.
The initial and detection packets are centered at
$\mathbf r_{\rm in}=(0.52L,0.22L)$ and
$\mathbf r_d=(0.24L,0.48L)$, respectively.
For Fig.~\ref{fig:billiard_survival}, we set
$\sigma=0.00225L=4.5a$ on the $L/a=2000$ grid.
For the GSE, the initial and detection packets have the same spin polarization, described by the spinor $(1,0)^{\mathsf T}$.
Both packets have most of their spectral weight at low energies.
To reduce the cost of computing $S_n$ in
Fig.~\ref{fig:billiard_survival}, we therefore retain the smallest window $\mathcal W$ that starts at the lowest energy and contains at least $90\%$ of each packet's spectral weight.
For the GSE, we use the combined weight of each Kramers pair to select the window. Within each retained pair, we keep only the component of the initial state along the projection of the detection state, as in Sec.~\ref{sec:ensembles}.

\begin{figure}[t]
    \centering
    \includegraphics[width=0.5\linewidth]
        {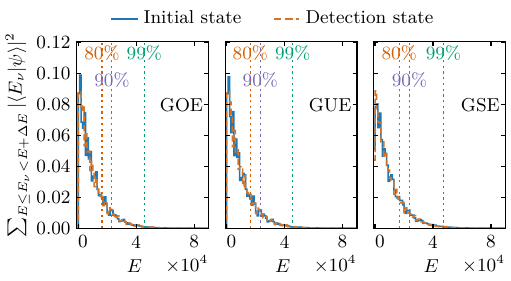}
    \caption{
    Spectral weights of the initial packet (blue solid) and
    detection packet (orange dashed) before projection at $L/a=300$
    and $\sigma=0.007L$. Each bin sums the squared overlaps over an
    energy interval of width $\Delta E=1000E_L$. The vertical lines
    mark the upper cutoffs for retaining at least $80\%$, $90\%$,
    and $99\%$ of each packet's weight. Most of the weight lies at
    low energies, while capturing the weak high-energy tails requires
    many additional eigenstates.}
    \label{fig:billiard_energy_weights}
\end{figure}

After projecting both packets onto $\mathcal W$, we normalize
them separately. The width of the window sets the measurement
period,
\begin{equation}
    \tau=\frac{2\pi}
    {E_{\max}^{\mathcal W}-E_{\min}^{\mathcal W}},
    \label{eq:billiard_window_period}
\end{equation}
where $E_{\max}^{\mathcal W}$ and $E_{\min}^{\mathcal W}$ are the
highest and lowest eigenenergies in $\mathcal W$. We then compute
$S_n$ using the two normalized packets and the eigenenergies
within this window.
The levels outside $\mathcal W$ carry little weight initially,
but they can still contribute to $S_n$ at late times. To
assess their contribution, we use a coarser grid ($L/a=300$)
on which we can compute the full spectrum. We keep the
geometry and packet centers fixed and set $\sigma=0.007L=2.1a$.
On this grid, we compare the full-spectrum survival curve
with those obtained by retaining at least $80\%$, $90\%$,
or $99\%$ of each packet's spectral weight.
Fig.~\ref{fig:billiard_energy_weights} illustrates the cost
of retaining the weak high-energy tails. In the GOE, for
instance, raising the threshold from $90\%$ to $99\%$ increases
the number of retained levels from $1118$ to $2251$.

Using Eq.~\eqref{eq:billiard_window_period} for each window
would change $\tau$ along with the number of retained levels.
To isolate the effect of truncation, we use the same period
for all four calculations within each symmetry class,
\begin{equation}
    \tau
    =\frac{2\pi}{E_{\max}^{\rm full}-E_{\min}^{\rm full}},
    \label{eq:billiard_full_period_test}
\end{equation}
where $E_{\max}^{\rm full}$ and $E_{\min}^{\rm full}$ are the
highest and lowest energies of the complete grid Hamiltonian
for each symmetry class.

\begin{figure}[t]
    \centering
    \includegraphics[width=0.5\linewidth]
        {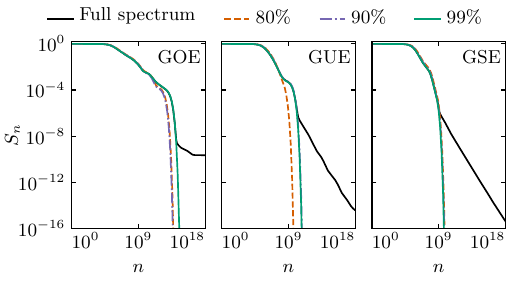}
    \caption{Survival probability $S_n$ at $L/a=300$ and
    $\sigma=0.007L$. Black curves show the full-spectrum results.
    Orange dashed, purple dash-dotted, and green solid curves
    correspond to windows retaining at least $80\%$, $90\%$, and
    $99\%$ of each original packet's spectral weight, respectively.
    All curves within a panel use the measurement period in
    Eq.~\eqref{eq:billiard_full_period_test}.
    The truncated evolutions follow the full-spectrum decay
    beyond the short initial transient. The largest deviations
    occur at very late times, when $S_n$ is already small.}
    \label{fig:billiard_window_comparison}
\end{figure}

In all three symmetry classes, the truncated calculations
reproduce the early-time behavior and the subsequent decay
of the full-spectrum curves
[Fig.~\ref{fig:billiard_window_comparison}]. The largest
deviations appear at very late times, when $S_n$ is already
small and sensitive to weakly populated states outside the
window. Accordingly, in Fig.~\ref{fig:billiard_survival} we
compare the decay with the predicted power laws after the
initial transient and before these late-time deviations set in.

\section{Survival in the circular ensembles}
\label{app:circular_ensembles}

For chaotic Floquet systems, the circular ensembles model
the unitary evolution over one driving period~\cite{Haake2018}.
To test the survival laws of Sec.~\ref{sec:dynamics} in this
setting, we sample the unitary operator in
Eq.~\eqref{eq:survival_operator} directly from the circular
orthogonal ensemble (COE), circular unitary ensemble (CUE),
or circular symplectic ensemble (CSE). With this direct sampling,
the survival probability as a function of $n$ is independent of
the measurement period $\tau$. We otherwise follow the
protocol of Sec.~\ref{sec:Measurementprotocol}, with the
initial and detection states specified in Ref.~\cite{Note1}.

\begin{figure}[h]
    \centering
    \setlength{\abovecaptionskip}{5pt}
    \includegraphics[width=0.5\linewidth]{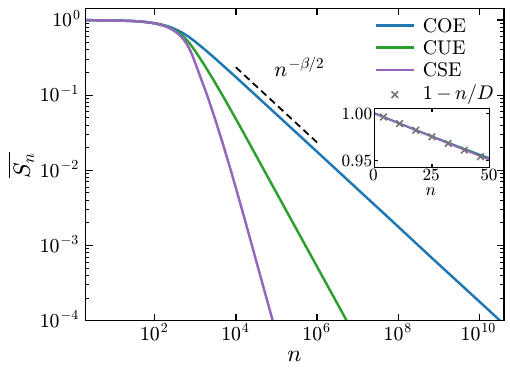}
    \caption{Survival dynamics in the three circular random-matrix
    ensembles. The blue, green, and purple curves show
    $\overline{S_n}$ for the COE, CUE, and CSE, respectively,
    averaged over $10^5$ independent realizations of each ensemble
    at $D=1000$. The common early-time decay crosses over to the
    symmetry-dependent power law $\overline{S_n}\propto n^{-\beta/2}$.
    The black dashed line is a guide to the eye for the COE.
    The inset shows the early-time behavior on linear axes for
    $0\leq n\leq50$. Gray crosses show $1-n/D$.}
    \label{fig:circular_survival}
\end{figure}

As shown in the inset of Fig.~\ref{fig:circular_survival},
the three survival curves nearly coincide at early times
and follow $1-n/D$, with a common decay coefficient of $1$.
At long times, however, the curves separate. The
power-law exponents are close to $-1/2$, $-1$, and $-2$ for
the COE, CUE, and CSE, respectively, in agreement with
Eq.~\eqref{eq:power_law_main}.

\clearpage

\end{document}